%% file: main.tex
\documentclass[11pt]{article}

\usepackage[margin=1in]{geometry}
\usepackage{times}
\usepackage{natbib}
\usepackage{graphicx}
\input{math_commands.tex}

\usepackage{amsmath,amssymb,amsthm,mathtools}
\usepackage{booktabs}
\usepackage{tikz}
\usetikzlibrary{arrows.meta,calc}
\usepackage{float}
\usepackage{flafter}
\usepackage{microtype}
\usepackage[hidelinks]{hyperref}
\usepackage{url}
\hypersetup{
  pdftitle={Linden: Linear-Typed Agent Collaboration},
  pdfauthor={Peixuan Liu}
}

\newcommand{\Share}{\ensuremath{\mathsf{Share}}}
\newcommand{\IO}{\ensuremath{\mathsf{IO}}}
\newcommand{\State}{\ensuremath{\mathsf{State}}}
\newcommand{\File}{\ensuremath{\mathsf{File}}}
\newcommand{\Human}{\ensuremath{\mathsf{Human}}}
\newcommand{\Agent}{\ensuremath{\mathsf{Agent}}}
\newcommand{\Term}{\ensuremath{\mathsf{Term}}}
\newcommand{\Message}{\ensuremath{\mathsf{Message}}}
\input{figures/trajectory-style}
\input{figures/result-palette}

\newtheorem{theorem}{Theorem}
\newtheorem{lemma}[theorem]{Lemma}
\newtheorem{corollary}[theorem]{Corollary}
\newtheorem{definition}[theorem]{Definition}

\title{Linden: Linear-Typed Agent Collaboration}

\author{Peixuan Liu\\Southern University of Science and Technology}
\date{}

\begin{document}

\maketitle

\begin{abstract}
Language-model agents increasingly collaborate over shared files, tools, and subagents, but common sandboxes provide mostly static authority boundaries and make reallocating authority as collaboration evolves difficult. We present \textbf{Linden}, a system for agent collaboration grounded in linear types. Linden represents each resource and its update authority as a linear value---one that cannot be duplicated and must be consumed exactly once---enforcing unique ownership while permitting explicit transfer. Resource versions and collections follow the same discipline; a read-only projection and \Share{} monad support runtime-mediated observation without conveying update authority. Humans, agents, and terminals form a participant tree that constrains lifecycle control and resource transfer while allowing flexible communication. We formalize Linden in a core calculus and prove type safety, unique ownership, role authenticity, capability confinement, and atomic observation. An executable language and runtime authority manager enforce these guarantees. We evaluate Linden through semantic tests, microbenchmarks, general-purpose terminal tasks, small-team coding, and large-scale collaboration. On Terminal-Bench 2.1, Linden with delegation improves success by 8.1 percentage points over a conventional sandbox. On CooperBench Flash, Linden-Coop exceeds Pi-Coop by 3.4 points, while Linden-Team attains the highest evaluated success rate, 89.7\%, including against Shepherd. On Silo-Bench's common completed set, Linden reaches 76\% success, 28 points above the strongest baseline, and coordinates 100 agents in a chain task through direct handoffs and independent recomputation.

\end{abstract}

\input{sections/01-introduction}

\input{sections/02-related-work}
\input{sections/03-linden}
\input{sections/04-programming-execution}
\input{sections/05-evaluation}

\input{sections/06-conclusion}

\input{sections/07-statements}

\bibliography{references}
\bibliographystyle{plainnat}

\appendix
\input{appendices/a-static-semantics}
\input{appendices/b-dynamic-semantics}
\input{appendices/c-soundness}
\input{appendices/d-programming-language}
\input{appendices/e-runtime-details}
\input{appendices/f-evaluation-details}
\input{appendices/g-case-studies}

\end{document}

%% file: math_commands.tex
\usepackage{amsmath,amsfonts,bm}

\def\eqref#1{equation~\ref{#1}}
\def\Eqref#1{Equation~\ref{#1}}

\def\1{\bm{1}}

\DeclareMathAlphabet{\mathsfit}{\encodingdefault}{\sfdefault}{m}{sl}
\SetMathAlphabet{\mathsfit}{bold}{\encodingdefault}{\sfdefault}{bx}{n}

%% file: figures/trajectory-style.tex
\definecolor{ltInk}{HTML}{263B4B}
\definecolor{ltLife}{HTML}{9BA8B2}
\definecolor{ltBlue}{HTML}{236C9C}
\definecolor{ltTeal}{HTML}{16847D}
\definecolor{ltRed}{HTML}{B25449}
\definecolor{ltPale}{HTML}{F1F5F8}
\tikzset{
 lt base/.style={x=1cm,y=-1cm,font=\sffamily\fontsize{8}{9.5}\selectfont,
 text=ltInk,>={Stealth[length=1.8mm,width=1.35mm]},
 line cap=round,line join=round},
 lt heading/.style={font=\sffamily\bfseries\fontsize{8.5}{10.5}\selectfont},
 lt tiny/.style={font=\sffamily\fontsize{7}{8.5}\selectfont},
 lt track/.style={draw=ltLife!90,line width=.9pt},
 lt life/.style={->,lt track},
 lt link/.style={->,draw=ltBlue,line width=1pt},
 lt message/.style={->,draw=ltTeal,densely dashed,line width=1pt},
 lt control/.style={->,draw=ltInk,densely dotted,line width=1pt},
 lt process/.style={->,draw=ltBlue,line width=1pt},
 lt association/.style={draw=ltBlue!62,line width=1pt},
 lt reject/.style={->,draw=ltRed,line width=1pt},
 lt box/.style={draw=ltInk!62,line width=.9pt,rounded corners=2.5pt,
 fill=ltPale,align=center,inner sep=5pt},
 lt label/.style={inner sep=1.5pt,fill=white,rounded corners=1.2pt,align=left},
 pics/human/.style={code={
 \draw[fill=ltPale,draw=ltInk!62,line width=.9pt] (0,0) circle (.255);
 \draw[ltInk,fill=white,line width=.9pt] (0,-.09) circle (.075);
 \draw[ltInk,line width=.9pt] (-.14,.16) .. controls (-.14,-.015) and (.14,-.015) .. (.14,.16);}},
 pics/agent/.style={code={
 \draw[fill=ltPale,draw=ltInk!62,line width=.9pt] (0,0) circle (.255);
 \draw[ltInk,fill=white,rounded corners=1.2pt,line width=.9pt] (-.16,-.11) rectangle (.16,.14);
 \draw[ltInk,line width=.9pt] (0,-.11)--(0,-.19);
 \fill[ltInk] (0,-.20) circle (.025);
 \fill[ltInk] (-.065,-.005) circle (.024);
 \fill[ltInk] (.065,-.005) circle (.024);
 \draw[ltInk,line width=.8pt] (-.065,.08)--(.065,.08);}},
 pics/term/.style={code={
 \draw[fill=ltPale,draw=ltInk!62,line width=.9pt] (0,0) circle (.255);
 \draw[ltInk,fill=white,rounded corners=1pt,line width=.9pt] (-.18,-.14) rectangle (.18,.14);
 \draw[ltInk,line width=.9pt] (-.11,-.055)--(-.045,0)--(-.11,.055) (.015,.055)--(.10,.055);}},
 pics/owned/.style={code={
 \draw[ltBlue,fill=white,line width=1pt] (-.16,.10)--(-.16,-.10)--(-.035,-.10)--(.015,-.055)--(.16,-.055)--(.16,.10)--cycle;
 \draw[ltBlue,line width=1.3pt] (.06,.12)--(.19,-.02);
 \draw[ltBlue,line width=.9pt] (.045,.14)--(.06,.10);}},
 pics/observed/.style={code={
 \draw[ltTeal,fill=white,line width=1pt] (-.16,.08)--(-.16,-.12)--(-.035,-.12)--(.015,-.075)--(.16,-.075)--(.16,.08)--cycle;
 \draw[ltTeal,fill=white,line width=1pt] (-.015,.10) .. controls (.055,-.005) and (.145,-.005) .. (.215,.10) .. controls (.145,.205) and (.055,.205) .. cycle;
 \fill[ltTeal] (.10,.10) circle (.025);}},
 pics/message/.style={code={
 \draw[ltTeal,fill=white,line width=1pt] (-.16,-.10) rectangle (.16,.10);
 \draw[ltTeal,line width=1pt] (-.16,-.10)--(0,.025)--(.16,-.10);}}
}
\newcommand{\ltParticipant}[5]{%
 \node[circle,minimum size=.51cm,inner sep=0pt,outer sep=0pt]
 (#5) at (#3,#4) {};
 \pic at (#5) {#1};
 \node[lt tiny,anchor=west,inner sep=1.5pt] at ($(#5)+(.31,0)$) {#2};}
\newcommand{\ltEvent}[3]{\coordinate (#1) at (#2,#3);\fill[ltInk] (#1) circle (1.65pt);}
\newcommand{\ltObject}[4]{%
 \pic at (#2,#3) {#1};
 \if\relax\detokenize{#4}\relax
 \else
 \node[anchor=west,lt label,lt tiny] at (#2+.25,#3) {#4};
 \fi}

%% file: figures/result-palette.tex
\definecolor{resultBaseline}{HTML}{929A9F}
\definecolor{resultComparison}{HTML}{5477A5}
\definecolor{resultLinden}{HTML}{28694F}

%% file: sections/01-introduction.tex
\section{Introduction}
\label{sec:introduction}

Collaboration is becoming an important means of extending the capabilities of
language-model agents. OpenAI recently reported a mathematical research effort
involving approximately 10,000 concurrent agents in its Navier--Stokes
investigation, illustrating the scale at which coordinated agents can
operate~\citep{openai2026navierstokes}. Apodex 1.1 develops coordination as a
learned capability, training agents to decompose tasks, delegate parallel work,
integrate asynchronous results, and replan~\citep{an2026apodex}. Yet scale alone
does not produce reliable collaboration: Silo-Bench finds that collective
success declines sharply as teams grow, even when the intended communication
structure is simple~\citep{zhang2026silobench}. As models increasingly decide
how work is organized, the collaboration itself becomes a program constructed
during execution.

Current coding-agent systems commonly allocate authority by placing an Agent in
a filesystem and network sandbox, with individual tool or command requests
subject to additional approval~\citep{microsoft2026agentpermissions,
anthropic2025sandboxing}. This provides a meaningful initial allocation, but
the allocation is largely static: changing sandbox boundaries as work moves
between Agents is cumbersome. Approvals can authorize individual exceptions,
yet repeatedly approving related operations neither updates the underlying
allocation nor records a durable transfer of authority. Because sandbox
configuration and approval decisions are maintained as separate mechanisms,
they do not fully coordinate how authority should move as Agents spawn,
delegate work, and complete their assignments.

Such collaborations need explicit rules for resource ownership, participant
lifecycles, and authority transfer. Linear types make these constraints
mechanically checkable while leaving models free to construct and revise the
collaboration. Prior results show that compiler feedback improves generated
programs across model--task configurations and that LLMs can repair real-world
Rust ownership and typing errors~\citep{mundler2026generativecompilation,
deligiannis2025rustassistant}. This suggests a useful division of labor: models
propose evolving programs, while mechanical checks enforce resource constraints.

We introduce \textbf{Linden}\footnote{The name combines \emph{lin-}, for linear
types, with the linden tree, evoking both Linden's branching participant
structure and the tree's historical role as a place for communal gathering and
deliberation~\citep{richter2016linden}.}, a language and runtime for dynamically
generated agent collaboration. Each resource is represented by a linear
complete value containing its identity, state, and unique update authority; it
may be transferred but not duplicated. Copyable pointers permit observation
and communication without recovering that authority. Humans, agents, and
terminals form a participant tree that governs lifecycle operations and
authority transfer, while role pointers support authenticated communication.
Authority therefore follows checked structural relationships, whereas messages
may follow the topology required by the task.

\begin{figure}[H]
\centering
\input{figures/introduction-overview}
\caption{Linden distinguishes ownership, observation, communication, and control
within a collaboration.}
\label{fig:introduction-overview}
\end{figure}
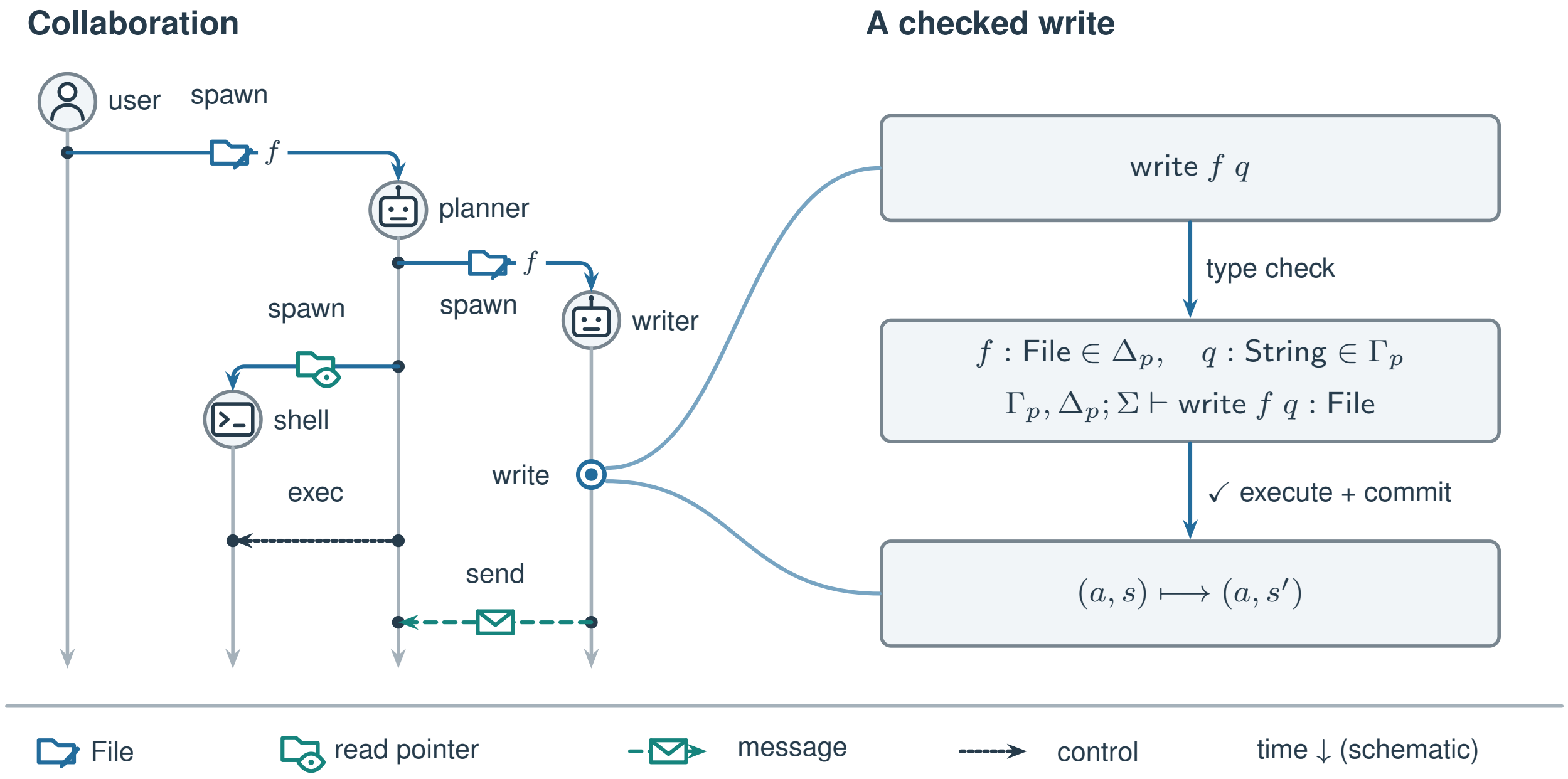

Figure~\ref{fig:introduction-overview} illustrates the distinction: file
ownership moves to the writer, read access is shared with the shell, and
execution and communication remain separately controlled.

Our contributions are:
\begin{itemize}
\item A core calculus that unifies resource state, linear update authority,
shared observation, participant lifecycles, and resource transfer, with proofs
of type safety, unique complete ownership, and role authenticity.
\item A collaboration language and runtime that implement these rules through
checked operations, persistent authority management, and mediated execution.
\end{itemize}

We evaluate Linden from everyday tool use to large-scale collaboration. On
Terminal-Bench 2.1, Linden with delegation improves success by 8.1 percentage
points over a conventional sandbox. On CooperBench Flash, Linden improves both
peer and managed-team collaboration, with Linden-Team reaching the highest
success rate among all evaluated conditions. On the common completed Silo-Bench
set, Linden reaches 76\% full-task success, 28 points above the strongest
baseline, and completes a 100-Agent dependency chain through direct handoffs
and independent recomputation.

%% file: figures/introduction-overview.tex
\resizebox{\linewidth}{!}{%
\begin{tikzpicture}[lt base]
\path[use as bounding box] (-.05,-.05) rectangle (14.15,7.05);
\node[lt heading,anchor=west] at (.05,.18) {Collaboration};
\node[lt heading,anchor=west] at (7.65,.18) {A checked write};

\ltParticipant{human}{user}{.55}{.90}{h}
\ltParticipant{agent}{planner}{3.55}{1.88}{p}
\ltParticipant{agent}{writer}{5.30}{2.88}{w}
\ltParticipant{term}{shell}{2.05}{3.78}{t}
\draw[lt life] (.55,1.155)--(.55,6.04);
\draw[lt life] (2.05,4.035)--(2.05,6.04);
\draw[lt life] (3.55,2.135)--(3.55,6.04);
\draw[lt life] (5.30,3.135)--(5.30,6.04);

\ltEvent{hs}{.55}{1.36}
\ltEvent{ps}{3.55}{2.36}
\ltEvent{ts}{3.55}{3.30}
\draw[lt link,rounded corners=3pt] (hs)-|(p.north);
\draw[lt link,rounded corners=3pt] (ps)-|(w.north);
\draw[lt link,rounded corners=3pt] (ts)-|(t.north);
\ltObject{owned}{2.02}{1.36}{$f$}
\ltObject{owned}{4.36}{2.36}{$f$}
\pic at (2.80,3.30) {observed};
\node[lt tiny,anchor=south] at (2.02,1.10) {spawn};
\node[lt tiny,anchor=north] at (4.28,2.55) {spawn};
\node[lt tiny,anchor=south] at (2.72,3.04) {spawn};

\ltEvent{wr}{5.30}{4.28}
\draw[fill=white,draw=ltBlue,line width=1.1pt] (wr) circle (.12);
\fill[ltBlue] (wr) circle (1.65pt);
\node[lt tiny,anchor=east] at (5.06,4.28) {write};
\ltEvent{exs}{3.55}{4.88}
\ltEvent{ext}{2.05}{4.88}
\draw[lt control] (exs)--(ext);
\node[lt tiny,anchor=south] at (2.80,4.66) {exec};
\ltEvent{ws}{5.30}{5.62}
\ltEvent{pr}{3.55}{5.62}
\draw[lt message] (ws)--(pr);
\pic at (4.43,5.62) {message};
\node[lt tiny,anchor=south] at (4.43,5.40) {send};

\node[lt box,minimum width=5.6cm,minimum height=.95cm] (call)
 at (10.73,1.50) {$\mathsf{write}\ f\ q$};
\node[lt box,minimum width=5.6cm,minimum height=1.10cm] (check)
 at (10.73,3.43)
 {$f:\File\in\Delta_p,\quad q:\mathsf{String}\in\Gamma_p$\\[4pt]
 $\Gamma_p,\Delta_p;\Sigma\vdash\mathsf{write}\ f\ q:\File$};
\node[lt box,minimum width=5.6cm,minimum height=.95cm] (commit)
 at (10.73,5.36) {$(a,s)\longmapsto(a,s')$};
\draw[lt association] (5.44,4.22)
 .. controls (6.60,4.22) and (6.65,1.50) .. (call.west);
\draw[lt association] (5.44,4.34)
 .. controls (6.60,4.34) and (6.65,5.36) .. (commit.west);
\draw[lt process] (call.south)--node[right,lt tiny] {type check} (check.north);
\draw[lt process] (check.south)--node[right,lt tiny]
 {$\checkmark$ execute + commit} (commit.north);

\draw[lt track] (0,6.38)--(14.10,6.38);
\ltObject{owned}{.45}{6.79}{File}
\ltObject{observed}{2.66}{6.79}{read pointer}
\draw[lt message] (5.65,6.79)--(6.35,6.79);
\pic at (6.0,6.79) {message};
\node[lt tiny,anchor=west] at (6.49,6.79) {message};
\draw[lt control] (8.65,6.79)--(9.25,6.79);
\node[lt tiny,anchor=west] at (9.39,6.79) {control};
\node[lt tiny,anchor=west] at (11.20,6.79) {time $\downarrow$ (schematic)};
\end{tikzpicture}%
}

%% file: sections/02-related-work.tex
\section{Related Work}
\label{sec:related-work}

Reliable agent collaboration intersects three lines of work: hierarchical
coordination, explicit and reversible execution state, and typed authority.
We review these areas in turn and situate Linden by how it combines participant
structure with transferable resource ownership.
\paragraph{Hierarchical human and agent collaboration.}
Hierarchical software collaboration predates LLM agents.  Chief programmer
teams assigned differentiated implementation and integration responsibilities
\citep{baker1972chief}; Linux development routes patches through recursive
maintainer hierarchies and a chain of trust \citep{linuxkerneldevelopment}.
These systems organize work and integration, but do not define the transfer of
unique write authority over a shared resource.  LLM frameworks
make collaboration programmable through conversation patterns in AutoGen
\citep{wu2023autogen}, role-specialized procedures in MetaGPT
\citep{hong2023metagpt}, and orchestration and replanning in Magentic-One
\citep{fourney2024magenticone}.  CooperBench nevertheless identifies
communication, commitment, and expectation failures in collaborative coding
\citep{khatua2026cooperbench}.  Linden gives the collaboration structure an
explicit authority semantics: Human, Agent, and terminal (Term) participants
share one tree; ownership transfers follow direct parent--child edges, and unforgeable
role pointers authorize specific participant operations.  Humans therefore
participate in the same structural discipline rather than appearing only as
external approval callbacks.  The tree constrains authority rather than message
routes: messages carry strings and do not transfer capabilities.

\paragraph{Resource state and reversible execution.}
Several systems make agent execution state explicit.  AgentSPEX specifies
typed workflow steps, control flow, explicit state, checkpointing, and logging
\citep{wang2026agentspex}.  AgentGit adds commit, revert, and branching to
multi-agent workflow state \citep{li2025agentgit}.  At the operating-system
level, BranchFS provides copy-on-write branch contexts with commit or abort and
process-group isolation \citep{wang2026branchfs}.  Most closely, Shepherd makes
tasks, effects, scopes, and execution traces first-class, and supports
Git-like reversible agent execution with a mechanized core
\citep{yu2026shepherd}.  Linden organizes these concerns around a uniform
resource representation: a complete value carries stable identity, state, and
unique update authority.  Its state may be ordinary or a persistent tree with
distinguished root and current nodes; reversible resources specialize this
representation without changing the ownership discipline.  Versioned Files
and rewind-capable Agents instantiate the same state-tree structure, which is
distinct from the participant tree.  Navigation changes only one resource's
current node: neither \texttt{checkout} nor \texttt{rewind!} retracts messages,
reverses ownership transfers, changes other resources, or reverses \IO.
An old checkpoint consequently cannot resurrect complete ownership.

\paragraph{Types, ownership, and capability enforcement.}
Linden builds on linear logic's resource interpretation
\citep{girard1987linear}, linear typing for safe destructive update
\citep{wadler1990linear}, and the coexistence of linear and unrestricted values
\citep{bernardy2018linearhaskell}.  Capability systems ground authority in
protected references rather than textual names \citep{dennis1966capabilities}.
For agent programs, ETAS separates escaping effects from persistent
requested-action traces, checks allow, deny, and temporal policies statically,
and retains residual runtime checks; effects alone are not permissions
\citep{tan2026etas}. Agent libOS supports persistent agent processes with
capability-controlled operations, attenuating delegation, and durable recovery
\citep{zhang2026agentlibos}. Linden focuses on the ownership semantics of
collaboration: complete resource values and path-described bundles carry
linear update authority, and transferring them consumes the sender's
corresponding ownership. Copyable pointers preserve shared observation without
duplicating that authority. A common participant tree constrains transfers and
lifecycle control across Humans, Agents, and Terms. Linden formalizes these
mechanisms in a core calculus establishing unique complete ownership, role
authenticity, and resource-local revision.

%% file: sections/03-linden.tex
\section{Core Theory}
\label{sec:linden}

Linden represents resource authority directly through linear values rather
than inferring it from an operation's effects. Each resource identity admits
at most one complete writer, preventing concurrent-write races on that
resource while allowing parallel updates to disjoint regions. Reversible
state is retained in persistent trees; irreversible effects remain recorded
in Agent history. This resource and version model is independent of Git:
file access and network IO follow a common authority discipline, and
participants can share one workspace under explicit resource grants without
requiring separate branches or worktrees.

\subsection{Linear Type for Resource and Authority}
\label{sec:linear-authority}

Linden's types form one hierarchy with two compatible refinements. Resource
types are linear types with stable identity and a read-only projection; path
resources add set-valued authority, while reversible resources add persistent
state trees. Human, Agent, and Term are resource types, while File is both
path-addressed and reversible.

\paragraph{Linear values.}
The typing judgment
\begin{equation}
  \Gamma;\Delta \vdash e:C
  \label{eq:typing-judgment}
\end{equation}
separates an unrestricted context $\Gamma$ from a linear context $\Delta$.
Strings, ordinary pointers, and participant role pointers reside in $\Gamma$,
where weakening and contraction are admissible.  Complete object values and
computations whose results contain complete ownership reside in $\Delta$ and
must be consumed exactly once.  A complete value
\begin{equation}
  (a,s):A
  \label{eq:complete-value}
\end{equation}
contains a stable identity $a$, a state component $s:\State_A$, and the unique
authority to update that state.  State updates consume one complete value and
return one with the same identity; transfer moves a complete value without
copying it; \texttt{spawn!} and \texttt{send} create complete values only at
fresh participant and message identities.  Hence every live identity satisfies
$N_{\Sigma}(a)\leq 1$ (Appendix~\ref{app:soundness}).
Consequently, a participant that retains complete File authority need not use
content hashes to detect another authorized Linden writer.

\paragraph{Resources and read projection.}
A resource type is a linear type whose complete values have stable identity and
admit the non-consuming projection
\begin{equation}
  \&(a,s)=a.
\end{equation}
From $(a,s):S$, the projection yields $a:\&S$ while retaining the complete value
for one later consuming use.  Pointers are unrestricted, and there is no rule
from $\&S$ back to $S$.  For a fixed identity, the corresponding linear fiber is
\begin{equation}
  S_a \triangleq \sum_{s:S}(\&s=a),
  \qquad
  S \simeq \sum_{a:\&S} S_a.
\end{equation}
The pointer does not construct an inhabitant of this fiber. Checkout-capable
Files and rewind-capable Agents instantiate the reversible-resource
refinement.

\paragraph{Shared observation.}

Observation through a pointer is runtime-mediated because another participant
may publish a new state between observations. Linden records this effect with
the \Share{} monad, while preserving linearity whenever the result contains
complete ownership. Shared observation may therefore be repeated or concurrent
without becoming a source of update authority; the complete rules appear in
Appendix~\ref{app:static-effects}.

\paragraph{Reversible resource types.}
When a resource $A$ retains history, its complete state remains
$s:\State_A$, with
\begin{equation}
  \State_A \triangleq
  \mathsf{Tree}^{\bullet\bullet}(\mathsf{Payload}_A),
  \label{eq:version-tree}
\end{equation}
a connected acyclic graph with a distinguished root $r$, a distinguished
current node $c$, and a $\mathsf{Payload}_A$ label at each node. For Files, the
node payload is $\mathsf{Payload}_{\File}=\mathsf{Absent}\mid
\mathsf{Present}(\mathsf{String})$.
Navigation selects an
existing $n\in V$ as current while preserving the graph and labels.  Growth
adds one fresh child of the current node and makes it current, so growth after
navigation creates a branch without discarding old nodes.  A versioned File
instantiates navigation as \texttt{checkout} and growth as \texttt{write}; an
Agent instantiates navigation as \texttt{rewind!}.  Rewind changes only the
Agent's current state node: messages, transfers, other resources, and \IO{}
remain unchanged.  Forward or compensating edge functions may realize this
transition, but they are not additional values or operations in the calculus.

\paragraph{Path resource types.}
Path resources lift authority from individual identities to sets generated by
path cones, union, intersection, difference, and singleton. Linden normalizes
these descriptions into disjoint regions. Before an address carries its own
state, it is split from the owning bundle: $S=\{a\}\sqcup(S-\{a\})$. The exact
resource then carries the state for $a$, while the residual bundle explicitly
excludes it. This refinement partitions existing authority without creating
privilege; Appendix~\ref{app:static-paths} gives the canonical form. The same
construction represents Web authority over host selectors.

\subsection{Participant Tree and Structural Authority}
\label{sec:participants}

Resource types determine what may be owned and observed; participant roles
determine who may transfer that authority and control its lifecycle.
Human, Agent, and Term are resource types arranged in one parent--child tree.
Agent supplies conversational and reversible behavior, Term supplies sandboxed
command execution, and Human participates through the same authority model.
For participant types $P,Q$, structural role pointers distinguish a direct
child $\&_{>}P$, a descendant
$\&_{>>}P$, and a direct parent $\&_{<}Q$. These roles arise from the live tree
recorded in runtime state and determine which participant operations are
available. They are capabilities justified by that relation, not the source
from which the relation is reconstructed; discarding a role does not remove
its edge. An ordinary pointer or displayed identifier cannot construct them.

\texttt{spawn!} creates a fresh child and the roles justified by its new edge,
atomically moving selected complete resources from the parent to the child.
Ownership subsequently moves only across direct edges: \texttt{give!}
transfers a complete value in either direction, while parent-side
\texttt{get!} retrieves one held by a direct child. A child cannot take a
resource from its parent, and descendant roles do not authorize transfers.
Provisioning and transfer preserve the resource's unique complete ownership.
A parent can also \texttt{rewind!} a direct
Agent child and \texttt{archive!} a stopped direct child, 
authorizing the local state navigation described above.

The same participant structure also unifies ordinary Agent returns and
authority coordination. An Agent reports results by sending a Message to its
parent and may use the same channel to request additional authority. The
request itself grants no authority; any subsequent transfer remains governed
by the participant tree.

Appendices~\ref{app:static-semantics}--\ref{app:soundness} give the complete
rules and establish preservation, relative progress, unique complete ownership,
capability confinement for \texttt{send}, role authenticity, version-tree
preservation, checkout locality, and atomic observation.

The next section follows these judgments through the programming interface and
runtime, using a collaboration task to connect resource authority to execution.

%% file: sections/04-programming-execution.tex
\section{Programming and Execution}
\label{sec:programming-execution}

\begin{figure}[ht]
\centering
\input{figures/collaboration-overview}
\caption{Checked execution and two collaboration patterns.
(a) Calls execute and commit only after checking. (b) A parent delegates
disjoint staging regions and reclaims them for integration. (c) Read-only
analysts report to a single output owner.}
\label{fig:collaboration-overview}
\end{figure}
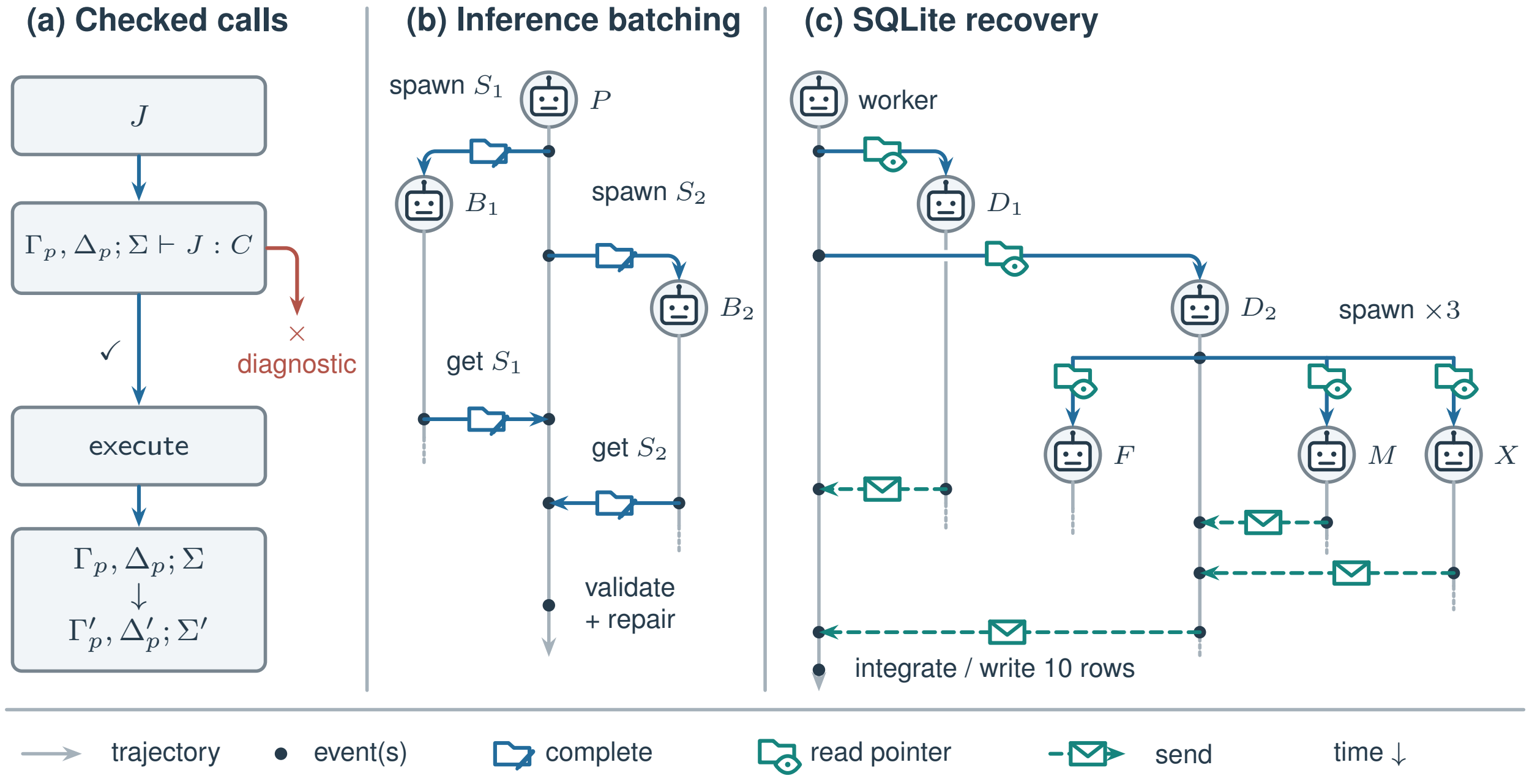

Linden exposes the operations of Section~\ref{sec:linden} through an imperative
language and participant-facing tools. The runtime checks and executes their
context transitions across files, model sessions, and terminal processes.
Figure~\ref{fig:collaboration-overview} connects this execution flow to
partitioned write delegation and recursive read-only analysis.

\subsection{Programming Language}
\label{sec:programming-language}

Commands lower through
$\mathsf{Source}\to\mathsf{AST}\to\mathsf{Checked\ IR}$.
For example, \texttt{write a q} elaborates to
\texttt{a = write a q}, consuming the complete File and rebinding its successor.
Projection \texttt{\&a} retains the complete binding. Participant-facing tools
resolve arguments to the same typed terms, allowing calls to be checked
incrementally during a collaboration. A reference such as \texttt{file:...}
names a resource whose usable authority comes from the caller's context.
Auto-refinement partitions a held region into selected resources and residual
authority; transferring the selection leaves the sender with the residual.

The checker tests ownership, structural roles, lifecycle premises, and path
refinement against the current contexts and a read-only view of published
state. A successful check produces a result type, proposed post-contexts, and
an effect classification; it does not update the live contexts.
Appendix~\ref{app:pl-details} specifies the surface
forms, typed references, and checking rules.

\subsection{Runtime Enforcement}
\label{sec:runtime-enforcement}

One session authority manager implements the sequence in
Figure~\ref{fig:collaboration-overview}(a). It first checks each call against
the caller's current authority and the published state. If the check succeeds,
it executes the concrete adapter operation; only if execution succeeds does it
commit the proposed post-contexts together with the published state. Rejected
calls do not execute, and a failed operation does not commit the proposed
post-contexts. A failed native File operation preserves the prior binding.
Human commands enter the same manager under the Human participant's authority.
Path canonicalization, sandbox configuration, and filesystem reconciliation
enforce these decisions on physical resources.

External commands run through Term participants with authority fixed for an
execution epoch. The \texttt{bash} tool provides a temporary Term lifecycle.
The sandbox restricts resource access during execution, while concurrent
native File reads return the last committed snapshot. Once foreground and
background work is quiescent, reconciliation publishes supported File changes
as one atomic multi-resource transition. Conflicting authority transfers wait
for this boundary. Agent checkpoints and File versions support the local
revision operations of Section~\ref{sec:linear-authority}.
Appendix~\ref{app:runtime-details} gives the epoch and history protocols.

Trace analyses of the batching and SQLite-recovery collaborations in
Figure~\ref{fig:collaboration-overview} appear in
Appendices~\ref{app:batching-case} and~\ref{app:sqlite-case}.

%% file: figures/collaboration-overview.tex
\resizebox{\linewidth}{!}{%
\begin{tikzpicture}[lt base]
\path[use as bounding box] (-.05,-.05) rectangle (14.15,7.34);
\draw[lt track] (3.35,.05)--(3.35,6.39)
               (7.05,.05)--(7.05,6.39);
\node[lt heading,anchor=west] at (.05,.18) {(a) Checked calls};
\node[lt heading,anchor=west] at (3.58,.18) {(b) Inference batching};
\node[lt heading,anchor=west] at (7.28,.18) {(c) SQLite recovery};

\node[lt box,minimum width=2.35cm,minimum height=.72cm] (call)
 at (1.23,1.05) {$J$};
\node[lt box,minimum width=2.35cm,minimum height=.84cm,lt tiny,inner sep=3pt] (check)
 at (1.23,2.28) {$\Gamma_p,\Delta_p;\Sigma\vdash J:C$};
\node[lt box,minimum width=2.35cm,minimum height=.72cm] (run)
 at (1.23,4.12) {$\mathsf{execute}$};
\node[lt box,minimum width=2.35cm,minimum height=1.0cm] (commit)
 at (1.23,5.55)
 {$\Gamma_p,\Delta_p;\Sigma$\\$\downarrow$\\$\Gamma'_p,\Delta'_p;\Sigma'$};
\node[lt tiny,text=ltRed,align=center,inner sep=2pt] (diagnostic)
 at (2.70,3.24) {$\times$\\diagnostic};
\draw[lt process] (call.south)--(check.north);
\draw[lt process] (check.south)--node[left,lt tiny] {$\checkmark$} (run.north);
\draw[lt process] (run.south)--(commit.north);
\draw[lt reject,rounded corners=3pt] (check.east)-|(diagnostic.north);

\ltParticipant{agent}{$P$}{5.04}{.90}{p}
\ltParticipant{agent}{$B_1$}{3.88}{1.87}{b1}
\ltParticipant{agent}{$B_2$}{6.25}{2.84}{b2}
\draw[lt life] (5.04,1.155)--(5.04,6.08);
\draw[lt track] (3.88,2.125)--(3.88,4.04);
\draw[lt track] (6.25,3.095)--(6.25,4.86);
\draw[lt track,densely dotted] (3.88,4.04)--(3.88,4.30)
 (6.25,4.86)--(6.25,5.12);
\ltEvent{s1}{5.04}{1.38}
\ltEvent{s2}{5.04}{2.35}
\draw[lt link,rounded corners=3pt] (s1)-|(b1.north);
\draw[lt link,rounded corners=3pt] (s2)-|(b2.north);
\pic at (4.48,1.38) {owned};
\pic at (5.65,2.35) {owned};
\node[lt tiny,anchor=south] at (4.10,1.03) {spawn $S_1$};
\node[lt tiny,anchor=south] at (5.98,2.02) {spawn $S_2$};
\ltEvent{get1s}{3.88}{3.87}
\ltEvent{get1t}{5.04}{3.87}
\ltEvent{get2s}{6.25}{4.65}
\ltEvent{get2t}{5.04}{4.65}
\draw[lt link] (get1s)--(get1t);
\draw[lt link] (get2s)--(get2t);
\pic at (4.46,3.87) {owned};
\pic at (5.65,4.65) {owned};
\node[lt tiny,anchor=south] at (4.45,3.60) {get $S_1$};
\node[lt tiny,anchor=south] at (5.80,4.40) {get $S_2$};
\ltEvent{integrate}{5.04}{5.60}
\node[lt tiny,anchor=west,align=left] at (5.24,5.60) {validate\\+ repair};

\ltParticipant{agent}{worker}{7.55}{.90}{sw}
\ltParticipant{agent}{$D_1$}{8.73}{1.87}{d1}
\ltParticipant{agent}{$D_2$}{11.09}{2.84}{d2}
\ltParticipant{agent}{$F$}{9.91}{4.20}{sf}
\ltParticipant{agent}{$M$}{12.27}{4.20}{sm}
\ltParticipant{agent}{$X$}{13.45}{4.20}{sx}
\draw[lt life] (7.55,1.155)--(7.55,6.40);
\draw[lt track] (8.73,2.125)--(8.73,4.65);
\draw[lt track] (11.09,3.095)--(11.09,5.90);
\draw[lt track] (9.91,4.455)--(9.91,4.70);
\draw[lt track] (12.27,4.455)--(12.27,4.95);
\draw[lt track] (13.45,4.455)--(13.45,5.42);
\draw[lt track,densely dotted]
 (8.73,4.65)--(8.73,4.88)
 (11.09,5.90)--(11.09,6.08)
 (9.91,4.70)--(9.91,4.93)
 (12.27,4.95)--(12.27,5.15)
 (13.45,5.42)--(13.45,5.64);
\ltEvent{ds1}{7.55}{1.38}
\ltEvent{ds2}{7.55}{2.35}
\draw[lt link,rounded corners=3pt] (ds1)-|(d1.north);
\draw[lt link,rounded corners=3pt,preaction={draw=white,line width=3pt}]
 (ds2)-|(d2.north);
\fill[ltInk] (ds2) circle (1.65pt);
\pic at (8.14,1.38) {observed};
\pic at (9.27,2.35) {observed};
\ltEvent{ds3}{11.09}{3.30}
\draw[draw=ltBlue,line width=1pt,rounded corners=3pt]
 (9.91,3.30)--(13.45,3.30);
\foreach \child/\xx in {sf/9.91,sm/12.27,sx/13.45}{
 \draw[lt link,rounded corners=3pt] (\xx,3.30)--(\child.north);
 \pic at (\xx,3.49) {observed};
}
\node[lt tiny,anchor=south] at (12.95,3.12) {spawn $\times3$};

\ltEvent{r1}{8.73}{4.52}
\ltEvent{r1t}{7.55}{4.52}
\draw[lt message] (r1)--(r1t);
\pic at (8.14,4.52) {message};
\ltEvent{rm}{12.27}{4.83}
\ltEvent{reportm}{11.09}{4.83}
\draw[lt message] (rm)--(reportm);
\pic at (11.68,4.83) {message};
\ltEvent{rx}{13.45}{5.30}
\ltEvent{reportx}{11.09}{5.30}
\draw[lt message] (rx)--(reportx);
\pic at (12.50,5.30) {message};
\ltEvent{r2}{11.09}{5.85}
\ltEvent{r2t}{7.55}{5.85}
\draw[lt message] (r2)--(r2t);
\pic at (9.30,5.85) {message};
\ltEvent{finalwrite}{7.55}{6.20}
\node[lt tiny,anchor=west] at (7.75,6.20) {integrate / write 10 rows};

\draw[lt track] (0,6.57)--(14.10,6.57);
\draw[lt life] (.15,6.98)--(.70,6.98);
\node[lt tiny,anchor=west] at (.84,6.98) {trajectory};
\fill[ltInk] (2.55,6.98) circle (1.65pt);
\node[lt tiny,anchor=west] at (2.72,6.98) {event(s)};
\ltObject{owned}{4.70}{6.98}{complete}
\ltObject{observed}{7.16}{6.98}{read pointer}
\draw[lt message] (9.70,6.98)--(10.40,6.98);
\pic at (10.05,6.98) {message};
\node[lt tiny,anchor=west] at (10.54,6.98) {send};
\node[lt tiny,anchor=west] at (12.20,6.98) {time $\downarrow$};
\end{tikzpicture}%
}

%% file: sections/05-evaluation.tex
\section{Evaluation}
\label{sec:evaluation}

We study enforcement (RQ1), runtime overhead (RQ2), task utility and dynamic
delegation (RQ3), small-team coding collaboration (RQ4), and large-scale
multi-agent collaboration (RQ5).
Appendix~\ref{app:evaluation-details} gives the experimental procedures and
detailed results.

\subsection{Safety and Runtime Overhead}
\label{sec:eval-safety-overhead}

\paragraph{RQ1: Semantic enforcement.}
Linden passes all 117 checker and runtime tests, including 28 tests targeting
ownership transfer, role authenticity, path isolation, revision, failure
atomicity, persistence, and physical enforcement. The suite confirms that
broader path grants cannot bypass transferred File authority, rewind does not
reverse completed transfers, rejected operations are atomic, and network
access requires Web authority. Appendix~\ref{app:eval-rq1} gives the complete
breakdown.

\paragraph{RQ2: Runtime overhead.}
We benchmark 40 cases across nine operation families on one host with model
calls disabled. Table~\ref{tab:runtime-cost} reports representative native and
Linden latencies; Appendix~\ref{app:eval-rq2} gives the sampling procedure and
complete results.

\begin{table}[ht]
\centering
\small
\caption{Runtime latency and absolute overhead for common operations.
Added latency is the difference between Linden and native p50.}
\label{tab:runtime-cost}
\begin{tabular}{llrrrr}
\toprule
Operation & Unit & Native p50 & Linden p50 & Linden p95 & Added latency\\
\midrule
Read & $\mu$s & 2.14 & 7.91 & 11.87 & $+5.77$\\
Write & ms & 1.68 & 5.64 & 6.56 & $+3.96$\\
Edit & ms & 1.55 & 5.78 & 6.85 & $+4.23$\\
Bash, new sandbox & ms & 5.57 & 24.83 & 26.21 & $+19.26$\\
\bottomrule
\end{tabular}
\end{table}

Linden adds 5.77\,$\mu$s per read and approximately 4\,ms per versioned write
or edit, and 19.26\,ms when creating a Bash sandbox.

\subsection{Task Utility and Dynamic Delegation}
\label{sec:eval-single-agent}

\begin{figure}[H]
\centering
\begin{minipage}[t]{0.48\linewidth}
\centering
{\small\textbf{Terminal-Bench 2.1}}\\[0.3em]
\input{figures/rq3-task-success}
\end{minipage}\hfill
\begin{minipage}[t]{0.48\linewidth}
\centering
{\small\textbf{CooperBench Flash}}\\[0.3em]
\input{figures/rq4-cb-success}
\end{minipage}
\caption{Task success in two evaluations. Left: 74 commonly graded
Terminal-Bench task--repetition pairs. Right: the common valid CooperBench
Flash set.}
\label{fig:tb-cb-success}
\end{figure}
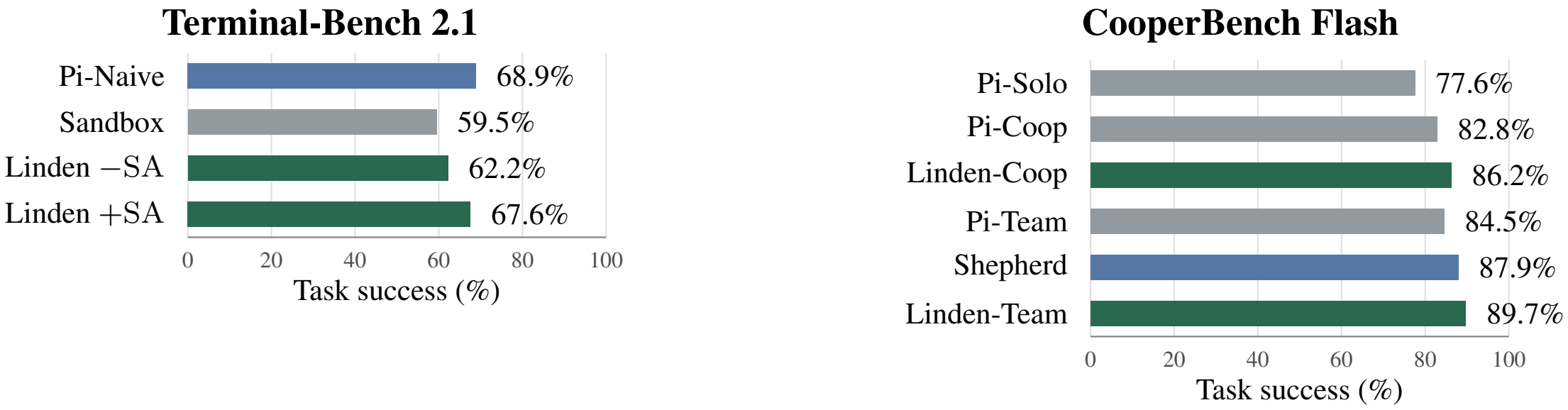

\paragraph{RQ3: Task completion.}
We evaluate Terminal-Bench 2.1~\citep{merrill2026terminalbench,terminalbench2026v21} with two
repetitions per task under four conditions: Pi-Naive, Sandbox, Linden without
additional Agent creation, and Linden with delegation. Conditions share the
model, prompt, and task-specific deadline. Figure~\ref{fig:tb-cb-success} (left)
reports the 74 task--repetition pairs graded in every condition. Linden +
Delegation reaches 67.6\% success, 8.1 points above Sandbox and within 1.4
points of Pi-Naive. Failed tool calls, including authority-boundary rejections,
are analyzed in Appendix~\ref{app:eval-rq3-failures}.
Trace inspection confirms that authority enforcement introduces friction:
Sandbox records 42 static or OS-level permission failures, while Linden +
Delegation records 87 role-topology rejections and 19 unauthorized file-access
attempts. These rejections make the enforced safety boundaries observable, but
also add coordination and recovery overhead relative to the less constrained
Pi-Naive condition.

\paragraph{Natural delegation.}
Among 70 Linden + Delegation trials with runtime metrics in the paired set,
67.1\% create additional Agents. In a successful MIPS-interpreter trial, the
parent delegates
executable analysis, source analysis, and runtime research to three read-only
children. Their reports identify a custom syscall convention, a 1\,GB BSS that
calls for sparse memory, and MIPS32r2 delay-slot semantics; the parent integrates
these constraints into an implementation that passes all grader checks.
Appendix~\ref{app:eval-rq3} gives the creation-count and depth
distributions.

\paragraph{File recovery.}
Versioned files support recovery after destructive tool effects. In both
WAL-recovery repetitions, the WAL file becomes absent after a SQLite probe.
The Agent inspects the File's version history, checks out its initial contents,
decodes the WAL, and produces the recovered records. Both repetitions pass all
seven grader checks. Capturing versions around Bash execution preserves the
input needed to continue after the destructive probe.

\paragraph{Persistent execution.}
Terms support another recurring requirement: keeping processes alive across
Agent interactions.  They are created in 33.8\% of the 74 paired Linden trials.
All four Linden model-inference trials use Terms with a single Agent and pass
all four service checks, including API availability.
Together, these results show how delegation, versioned files, and persistent
processes support different parts of task execution.  Across 70 usage-complete
pairs, aggregate token consumption under Linden + Delegation is a median 2.32
times that under Linden.

\subsection{Small-Team Coding Collaboration}
\label{sec:eval-collaboration}

\paragraph{RQ4: Small-team collaboration.}
On CooperBench Flash, we compare Pi-Solo, peer and lead--member Pi teams,
corresponding Linden teams, and Shepherd~\citep{khatua2026cooperbench,
yu2026shepherd}. All conditions use the same model, reasoning level, task
inputs, and feature graders; Figure~\ref{fig:tb-cb-success} (right) reports the
common valid set, and Appendix~\ref{app:eval-rq4} gives the complete protocol.
Linden-Team reaches 89.7\%, exceeding Pi-Team by 5.2 points and Shepherd by 1.7;
Linden-Coop exceeds Pi-Coop by 3.4 points.

\paragraph{Integrating overlapping changes.}
CooperBench requires independently assigned feature work to survive in one
joint patch, especially when features touch the same source file. In the Jinja
loader task, path normalization and automatic cache invalidation both modify
\texttt{src/jinja2/loaders.py}. In both repetitions, Pi-Team's lead treats the
member's cache-invalidation work as outside the requested scope and removes it,
so the resulting patches pass path normalization but fail cache invalidation.
Linden-Team retains both assignments and transfers the file first to the
normalization worker and then to the cache-invalidation worker. Both resulting
patches preserve the two implementations and pass both feature graders,
showing how explicit ownership handoffs turn overlapping edits into an ordered
integration sequence.

\subsection{Large-Scale Multi-Agent Collaboration}
\label{sec:eval-large-scale}

\paragraph{RQ5: Collaboration at scale.}
We compare Linden with Silo-Bench's P2P, Broadcast, and shared-file-system
conditions at $N\in\{2,10,50,100\}$ Agents~\citep{zhang2026silobench}.
Conditions share models, instances, budgets, and deadlines, and each Agent
begins with one private shard. Figure~\ref{fig:silo-success} reports both the
common completed set and all initiated trials; Appendix~\ref{app:eval-rq5}
gives complete execution status and scale breakdowns.

\begin{figure}[ht]
\centering
\input{figures/rq5-silo-success}
\caption{Full-task success on Silo-Bench. Left: common completed instances and
all initiated trials. Right: all-initiated results by task family; success
requires every Agent to be correct.}
\label{fig:silo-success}
\end{figure}

Linden reaches 76\% success on the common completed set, 28 points above SFS,
and solves every instance solved by any baseline. Across all initiated trials,
it reaches 22.5\%, versus 10.8\% for the strongest baselines. The gain is
concentrated in aggregation and local-dependency tasks, while global
reorganization remains close. Linden uses more recorded tokens but reduces
median wall-clock time by 66--69\% relative to the round-synchronous baselines.

\paragraph{Flexible communication under checked authority.}
Agent pointers identify message recipients, while structural roles expose
participant relationships and govern lifecycle and authority transfer.
Read-only pointers weaken authority-bearing values into copyable observation
capabilities. Linden can therefore construct task-specific communication
overlays while keeping update authority unique and structurally checked.

The task families exercise two consequences of this design. Aggregation tasks
require a local fact to reach every decision maker: in Any Match at $N=10$,
Agent~8 sends the only positive observation directly to its nine peers, and
Linden reaches 10/10 correct Agents, compared with 8/10 for SFS, 6/10 for P2P,
and 4/10 for Broadcast. Local-dependency tasks instead require task-shaped
handoffs: in Pipeline Hash, Agent~$i$ exchanges chain state with adjacent peers,
while delayed predecessors can be handled by independently recomputing the
public prefix. The same overlay scales to the 100-Agent run, where every Agent
produces the correct output after 346 successful direct sends. In both cases,
the message graph follows the computation without transferring ownership of
the private shards.

%% file: figures/rq3-task-success.tex
\begingroup
\begin{tikzpicture}[x=0.039cm,y=0.43cm,font=\scriptsize]
  \foreach \tick in {0,20,40,60,80,100} {
    \draw[black!12] (\tick,-0.5) -- (\tick,3.5);
    \node[below,font=\tiny,text=black!70] at (\tick,-0.5) {\tick};
  }
  \draw[black!50] (0,-0.5) -- (100,-0.5);
  \foreach \position/\value/\barcolor in
    {3/68.9/resultComparison,2/59.5/resultBaseline,
     1/62.2/resultLinden,0/67.6/resultLinden} {
    \fill[\barcolor] (0,{\position-0.27}) rectangle (\value,{\position+0.27});
    \node[anchor=west] at ({\value+1.5},\position) {\value\%};
  }
  \node[anchor=east] at (-2,3) {Pi-Naive};
  \node[anchor=east] at (-2,2) {Sandbox};
  \node[anchor=east] at (-2,1) {Linden $-\mathrm{SA}$};
  \node[anchor=east] at (-2,0) {Linden $+\mathrm{SA}$};
  \node at (50,-1.7) {Task success (\%)};
\end{tikzpicture}
\endgroup

%% file: figures/rq4-cb-success.tex
\begingroup
\begin{tikzpicture}[x=0.039cm,y=0.43cm,font=\scriptsize]
  \foreach \tick in {0,20,40,60,80,100} {
    \draw[black!12] (\tick,-0.5) -- (\tick,5.5);
    \node[below,font=\tiny,text=black!70] at (\tick,-0.5) {\tick};
  }
  \draw[black!50] (0,-0.5) -- (100,-0.5);
  \foreach \position/\value/\barcolor in
    {5/77.6/resultBaseline,4/82.8/resultBaseline,3/86.2/resultLinden,
     2/84.5/resultBaseline,1/87.9/resultComparison,0/89.7/resultLinden} {
    \fill[\barcolor] (0,{\position-0.27}) rectangle (\value,{\position+0.27});
    \node[anchor=west] at ({\value+1.5},\position) {\value\%};
  }
  \node[anchor=east] at (-2,5) {Pi-Solo};
  \node[anchor=east] at (-2,4) {Pi-Coop};
  \node[anchor=east] at (-2,3) {Linden-Coop};
  \node[anchor=east] at (-2,2) {Pi-Team};
  \node[anchor=east] at (-2,1) {Shepherd};
  \node[anchor=east] at (-2,0) {Linden-Team};
  \node at (50,-1.7) {Task success (\%)};
\end{tikzpicture}
\endgroup

%% file: figures/rq5-silo-success.tex
\begingroup
\begin{minipage}[t]{0.55\linewidth}
\vspace{0pt}
\centering
{\footnotesize\textbf{Overall full-task success}}\\[-0.2em]
\begin{tikzpicture}[x=0.052cm,y=0.29cm,font=\scriptsize]
  \foreach \tick in {0,20,40,60,80,100} {
    \draw[black!12] (\tick,-0.5) -- (\tick,7.5);
    \node[below,text=black!70] at (\tick,-0.5) {\tick};
  }
  \draw[black!50] (0,-0.5) -- (100,-0.5);
  \foreach \position/\value/\barcolor/\shade in
    {7/16/resultBaseline/100,6/3.3/resultBaseline/38,
     5/40/resultBaseline/100,4/10.8/resultBaseline/38,
     3/48/resultBaseline/100,2/10.8/resultBaseline/38,
     1/76/resultLinden/100,0/22.5/resultLinden/38} {
    \fill[\barcolor!\shade] (0,{\position-0.32}) rectangle
      (\value,{\position+0.32});
    \node[anchor=west] at ({\value+1.2},\position) {\value\%};
  }
  \node[anchor=east] at (-2,6.5) {P2P};
  \node[anchor=east] at (-2,4.5) {Broadcast};
  \node[anchor=east] at (-2,2.5) {SFS};
  \node[anchor=east] at (-2,0.5) {Linden};
  \fill[black!65] (2,8.1) rectangle (7,8.46);
  \node[anchor=west] at (9,8.28) {Paired completed};
  \fill[black!24] (52,8.1) rectangle (57,8.46);
  \node[anchor=west] at (59,8.28) {All initiated};
\end{tikzpicture}
\end{minipage}\hfill
\begin{minipage}[t]{0.43\linewidth}
\vspace{0pt}
\centering
{\footnotesize\textbf{Full-task success by task family}}\\[0.55em]
\scriptsize
\setlength{\tabcolsep}{2.4pt}
\renewcommand{\arraystretch}{1.35}
\begin{tabular}{@{}lrrrr@{}}
\toprule
& P2P & Bcast & SFS & Linden \\
\midrule
Aggregation & 2/40 & 8/40 & 8/40 & \textbf{14/40} \\
Local dependencies & 1/40 & 2/40 & 3/40 & \textbf{9/40} \\
Global reorganization & 1/40 & 3/40 & 2/40 & \textbf{4/40} \\
\bottomrule
\end{tabular}\\[0.45em]
{\scriptsize All initiated; 40 trials per cell.}
\end{minipage}
\endgroup

%% file: sections/06-conclusion.tex
\section{Conclusion}
\label{sec:conclusion}

Linden represents collaboration authority as typed program state: linear
values preserve unique update authority, read-only pointers permit shared
observation, and participant roles govern lifecycle operations and transfer.
Its calculus, language, and runtime carry these guarantees from formal
semantics to execution.

Linden passes all 117 enforcement tests with approximately 4\,ms of added
latency for versioned writes and edits. Delegation improves Terminal-Bench
success by 8.1 points over Sandbox; Linden-Team leads the evaluated CooperBench
conditions; and Linden exceeds the strongest Silo-Bench baseline by 28 points
on the common completed set while completing a 100-Agent dependency chain.

Through the Curry--Howard correspondence, proof obligations may be represented
as linear resources and dynamically delegated among cooperating prover Agents,
extending Linden toward multi-prover systems.

A separate direction is controlled recursive self-improvement: lower-level
Agents may optimize delegated components while higher-level participants retain
authority over their evaluation and integration.

%% file: sections/07-statements.tex
\section*{AI Use Statement}
AI tools were used to assist with software development and manuscript drafting.
The author reviewed the resulting code, mathematical statements, citations,
experimental records, and prose, and remains responsible for the paper's claims.

\section*{Reproducibility Statement}
The static semantics, dynamic semantics, and proof sketches appear in
Appendices~\ref{app:static-semantics}--\ref{app:soundness}.  The language and
runtime boundary is documented in Appendices~\ref{app:pl-details} and
\ref{app:runtime-details}, Appendix~\ref{app:evaluation-details} records the
experimental conditions, metrics, and artifact requirements, and
Appendix~\ref{app:case-studies} traces the collaboration examples.  The
implementation and tests are available at
\url{https://anonymous.4open.science/r/linden/README.md}. The arXiv ancillary
supplement provides trial-level outcomes and scripts for
recomputing the reported aggregate results.

%% file: appendices/a-static-semantics.tex
\section{Static Semantics}
\label{app:static-semantics}

For each live participant $p$, let $\Gamma_p$ and $\Delta_p$ be its
unrestricted and linear contexts, and write
$\Xi\triangleq\{\Gamma_p;\Delta_p\}_{p\in\mathcal P}$ for the finite context
map. The local judgment is $\Gamma_p;\Delta_p\vdash e:C$. Strings, ordinary
pointers, and participant role pointers reside in $\Gamma_p$; complete object
values and computations whose results contain complete ownership reside in
$\Delta_p$. Weakening and contraction are admissible only in the former.

Operations that may change several participant contexts use the abstract
input/output judgment
\begin{equation}
  \Xi;\Sigma\text{-view}\vdash_p J:C
  \dashv
  \Xi';\mathit{effect},
  \label{eq:algorithmic-judgment}
\end{equation}
where $p$ invokes $J$. The primed contexts and allowed effect are an
intermediate checked result, not a new semantic state. Only successful
realization commits $\Xi'$ together with the corresponding $\Sigma'$.
Rejecting or abandoning the proposal before commit leaves the corresponding
contexts and published states unchanged. The core calculus abstracts from how
an implementation performs, waits for, or retries that realization.

\subsection{Types and Linear Contexts}
\label{app:static-types}

The selected types are
\begin{equation}
\begin{array}{rcl}
C,D &::=& \mathbf 1
\mid \mathsf{String}
\mid \File
\mid \Human
\mid \Agent
\mid \Term
\mid \Message\\
&&{}\mid \mathsf{Bundle}_A(R)
\mid \&S
\mid \&_{>}P
\mid \&_{>>}P
\mid \&_{<}P\\
&&{}\mid C\otimes D
\mid C\multimap D
\mid \Share\,C
\mid \IO\,C,
\end{array}
\label{eq:type-grammar}
\end{equation}
where $S$ ranges over resource types, $P$ over participant types, $A$ over
path-addressed resource types, and $\mathsf{Bundle}_A(R)$ is authority over atoms in
$R$. Selected value forms are
\begin{equation}
\begin{array}{rcl}
v &::=& ()\mid q\mid(a,s)\mid a\mid(a,\rho)
       \mid\mathsf{bundle}_A(R)\mid(m,\mathsf{Msg}(q)).
\end{array}
\label{eq:value-forms}
\end{equation}
The typing derivation distinguishes an ordinary identity $a:\&A$ from a
complete value $(a,s):A$, while $\rho\in\{>,>>,<\}$ distinguishes structural
roles. Complete values, Messages, and bundles are linear. Strings, unit,
ordinary pointers, and role pointers are unrestricted. Products and
computations are linear whenever they contain a linear component; in
particular, $\Share\,C$ is linear when $C$ is.

The standard linear rules split $\Delta$ disjointly between premises and
substitute a linear value exactly once. State components contain no update
authority. For a reversible resource, $\mathsf{Payload}_A$ is additionally
capability-free: it contains neither a complete value nor a participant role.
This restriction prevents navigation to an old payload from restoring
authority. A path description denotes atoms but is not a second authority.

Identity projection is the distinguished non-consuming observation of a linear
entry:
\begin{equation}
  \frac{x:S\in\Delta\qquad S\ \mathsf{resource}}
       {\Gamma;\Delta\vdash \&x:\&S}.
  \label{rule:projection}
\end{equation}
The conclusion retains the same $\Delta$.  No rule converts $\&S$ back into
$S$.

The structural conversions are one-way:
\begin{equation}
  \frac{\Gamma;\Delta\vdash e:\&_{>}P}
       {\Gamma;\Delta\vdash e:\&_{>>}P},
\qquad
  \frac{\Gamma;\Delta\vdash e:\&_{>}P}
       {\Gamma;\Delta\vdash e:\&P},
\qquad
  \frac{\Gamma;\Delta\vdash e:\&_{<}P}
       {\Gamma;\Delta\vdash e:\&P}.
  \label{rule:role-conversions}
\end{equation}
These rules forget directness or direct-edge authority.  There are no converse
rules and no erasure from $\&_{>>}P$ to $\&P$.

\subsection{Path Resource Descriptions}
\label{app:static-paths}

For identities of a resource $A$ ordered by a subpath relation $\leq$, define
\begin{equation}
  \mathsf{Set}(\&A)\triangleq \&A\to\mathsf{Prop},
  \qquad
  \mathsf{path}_A(\pi)(a)\triangleq(a\leq\pi).
\end{equation}
Cones generated by path expressions form a laminar family. Sets produced by
union, intersection, difference, and singleton therefore have the canonical
form
\begin{equation}
  \bigsqcup_i\bigl(
  \mathsf{path}_A(\pi_{i,0})-
  \mathsf{path}_A(\pi_{i,1})-\cdots-
  \mathsf{path}_A(\pi_{i,k_i})\bigr).
  \label{eq:path-normal-form}
\end{equation}
A value $\mathsf{bundle}_A(R):\mathsf{Bundle}_A(R)$ compactly records complete
authority over the atoms in $R$ but stores no per-address state. When a
successful operation materializes $a\in R$ with $s:\State_A$, the calculus uses
the meta-level refinement
\begin{equation}
  \mathsf{bundle}_A(R)
  \rightsquigarrow_a
  (a,s):A\otimes\mathsf{bundle}_A(R-\{a\}).
  \label{rule:path-materialize}
\end{equation}
This is bookkeeping within the same successful atomic transition, not a source
primitive or an intermediate state. The calculus constrains the result to have
type $\State_A$ but leaves the concrete production of $s$ to the resource
adapter.

For a context map $\Xi$, define complete-authority coverage by
\begin{equation}
\mathsf{cov}_{\Xi}(a)\triangleq
\#\{(a,s):A\text{ in }\Xi\}
+\#\{\mathsf{bundle}_A(R)\text{ in }\Xi\mid a\in R\}.
\label{eq:path-coverage}
\end{equation}
Exact values and complete bundles must have pairwise-disjoint coverage.
Unrestricted pointers are not counted and may overlap. For Files,
$\mathsf{Payload}_{\File}=\mathsf{Absent}\mid
\mathsf{Present}(\mathsf{String})$, so a stable materialized location may have
an absent payload. The two system instances are $\mathsf{path}_{\File}$ for
file locations and $\mathsf{path}_{\mathsf{Web}}$ for host selectors ordered
by subdomain.

\subsection{\texorpdfstring{\Share{} and \IO{}}{Share and IO} Computations}
\label{app:static-effects}

The effect operations are
\begin{equation}
\begin{aligned}
  \mathsf{return}&:C\multimap\Share\,C,\\
  \mathsf{bind}&:\Share\,C\otimes(C\multimap\Share\,D)
                  \multimap\Share\,D.
\end{aligned}
\end{equation}
If $C$ contains complete ownership, then $\Share\,C$ is itself linear. This
prevents duplication of a suspended \texttt{get!} or any other computation
that will produce a complete value. \Share{} therefore accounts for effectful
observation but is neither an inferred authority summary nor a substitute for
ownership.

The sole cross-effect rule is

\begin{equation}
  \frac{\Gamma;\Delta\vdash e:\Share\,C}
       {\Gamma;\Delta\vdash e:\IO\,C}.
  \label{rule:share-io}
\end{equation}
There is no converse rule, so composition in \Share{} cannot introduce an
explicitly external operation.

\subsection{Resource, Participant, and Communication Operations}
\label{app:static-operations}

Messages are consumable linear information:
\begin{equation}
  \Message ::= \mathsf{Msg}(\mathsf{String}),
  \qquad
  (m,\mathsf{Msg}(q)):\Message.
\end{equation}
A single \texttt{receive} consumes a finite batch selected by an abstract
relation $\mathsf{select}_p(h,\Xi)$, where the optional $h$ restricts the
sender, and returns its deterministic String encoding. The core theory uses
only finiteness and linear consumption; ordering, delivery classes, and queue
representation belong to the runtime refinement.

The principal ordinary signatures are
\begin{equation}
\begin{aligned}
\mathsf{read}
  &: \&\File \to \Share\,\mathsf{Payload}_{\File},\\
\mathsf{write}
  &: \File\otimes\mathsf{String}\multimap\File,\\
\mathsf{edit}
  &: \File\otimes\mathsf{String}\otimes\mathsf{String}
     \multimap\File,\\
\mathsf{listen}
  &: \&_{>>}P\to\Share\,\mathsf{String},\\
\mathsf{wait}_{\rho}
  &: \&_{>>}P\to\Share\,\mathbf 1,\\
\mathsf{interrupt}
  &: \&_{>>}P\to\Share\,\mathbf 1,\\
\mathsf{stop}
  &: \&_{>>}P\to\Share\,\mathbf 1,\\
\mathsf{reason}
  &: \Share\,\mathsf{String},\\
\mathsf{send}
  &: \&H\otimes\mathsf{String}\to\Share\,\mathbf 1,\\
\mathsf{send}
  &: \&_{>>}H\otimes\mathsf{String}\to\Share\,\mathbf 1,\\
\mathsf{receive}
  &: \to\Share\,\mathsf{String},\\
\mathsf{receive}
  &: \&H\to\Share\,\mathsf{String},\\
\mathsf{steer}
  &: \&_{>>}\Agent\otimes\mathsf{String}\to\Share\,\mathbf 1,\\
\mathsf{exec}
  &: \&_{>>}\Term\otimes\mathsf{String}\to\IO\,\mathbf 1,\\
\mathsf{input}
  &: \&_{>>}\Term\otimes\mathsf{String}\to\IO\,\mathbf 1,
\end{aligned}
\label{eq:ordinary-signatures}
\end{equation}
where $H$ ranges over Human and Agent, and
$\rho\in\{\mathsf{ready},\mathsf{stopped}\}$. Read observes
$\mathsf{Payload}_{\File}$ at the current node and does
not consume its pointer. Write and edit consume one complete File and return
one with the same identity; edit additionally requires a present state
containing the designated occurrence. Lifecycle predicates are abstract
availability premises here: they determine whether wait, exec, input, or
archive has a rule, but the calculus does not model the scheduler or the
intermediate process states by which an implementation establishes them.

Reason is available only in the current Human or Agent context.  Send targets a
Human or Agent and creates a fresh Message without changing the target's
complete value.  Receive is available only to Human or Agent; its optional
sender filter requires an ordinary Human/Agent pointer.  The separate
descendant-target send rule does not manufacture such a pointer.  Steer is
Agent-specific.  Exec requires a ready Term and input requires a running Term.

Log is available to an Agent for itself and to any participant for a strict
descendant Agent or Term:
\begin{equation}
  \frac{[a:\&\Agent]_p\qquad a=p}
       {\mathsf{log}_p(a):\Share\,\mathsf{String}}
\quad
  \frac{[(a,>>):\&_{>>}\Agent]_p}
       {\mathsf{log}_p((a,>>)):\Share\,\mathsf{String}}
\quad
  \frac{[(t,>>):\&_{>>}\Term]_p}
       {\mathsf{log}_p((t,>>)):\Share\,\mathsf{String}}.
\label{rule:log}
\end{equation}
Agent log exposes its published version-tree observation and scoped state
identifiers.  Term log exposes completed epoch and command records.  Neither
form grants authority, and Human history is not defined by the calculus.

The privileged \texttt{give!} macro transfers a complete resource or grants a
read pointer across a direct edge:
\begin{equation}
\begin{aligned}
  \mathsf{give!}
    &: \&_{\sim}P\otimes S\multimap\Share\,\mathbf 1,\\
  \mathsf{give!}
    &: \&_{\sim}P\otimes\&S\to\Share\,\mathbf 1,
  \qquad \sim\in\{<,>\}.
\end{aligned}
\label{eq:give-signatures}
\end{equation}
Parent-side \texttt{get!} is indexed by the selected stable identity:
\begin{equation}
  \frac{[(a,>):\&_{>}P]_p\qquad[(b,s):S]_a
        \qquad S\ \mathsf{resource}}
       {\mathsf{get!}_p((a,>),b)\Downarrow(b,s):S}.
  \label{rule:get}
\end{equation}
The selector $b$ is resolved at the tool/runtime boundary; it is not an
additional source capability.  A child has no symmetric rule for taking a
complete value from its parent.

\subsection{Participant Tree Methods}
\label{app:static-tree}

The live parent--child relation is structural runtime state. Role pointers are
capabilities derived from and checked against that relation; retaining or
discarding a role neither creates nor removes an edge.

Let $p:Q$ spawn a fresh child $a:P$ with initial state $s_0$.  The atomic
structural postcondition is
\begin{equation}
  [(a,s_0):P]_a,\qquad
  [(a,>):\&_{>}P]_p,\qquad
  [(p,<):\&_{<}Q]_a,
  \label{eq:spawn-direct-post}
\end{equation}
together with
\begin{equation}
  [(a,>>):\&_{>>}P]_h
  \qquad\text{for every }h\longrightarrow^{+}p.
  \label{eq:spawn-ancestor-post}
\end{equation}
The same transition provisions selected permissions.  It moves each selected
complete value from parent to child and may make existing unrestricted
non-role permissions available according to their unrestricted status.  It
creates no other role pointer.  Freshness prevents a second complete
participant value for an existing identity.

The common \texttt{archive!} method requires
$(a,>):\&_{>}P$ and $\mathsf{Stopped}(a)$.  It atomically folds the stopped
subtree from its leaves. Here $\mathsf{Stopped}$ is an abstract availability
premise; its concrete realization is outside the calculus. At each recursive
stage, a leaf's complete external resources move across its direct edge to its
parent; that leaf's internal participant and Message values are consumed, and
all roles justified by the removed edge are removed from the abstract context
map. Repeating this adjacent fold moves the remaining external authority across
the original direct-child edge to the caller. The recursion is not externally
observable: the whole fold commits as one macro transition. Unrestricted
non-role external permissions held only in removed contexts are projected to
the caller, whereas existing ordinary pointers elsewhere are not revoked. A
descendant role and a merely ready child do not satisfy the rule.

\subsection{Version Navigation}
\label{app:static-version}

For a reversible resource $A$, its complete state is
$\State_A\triangleq
\mathsf{Tree}^{\bullet\bullet}(\mathsf{Payload}_A)$.
If $(a,s):\File$, $s:\State_{\File}$, and
$n$ belongs to the node set $V$ of $s$, then
\begin{equation}
  \mathsf{checkout}((a,s),n):\File.
  \label{rule:checkout}
\end{equation}
This rule schema is indexed by a mathematical node of the particular state
tree; it introduces no polymorphic node type.

If $(a,>):\&_{>}\Agent$ is held by the direct parent, the child's state is
$\State_{\Agent}=\mathsf{Tree}^{\bullet\bullet}
(\mathsf{Payload}_{\Agent})$, and $n$ belongs to that tree, then
\begin{equation}
  \mathsf{rewind!}((a,>),n):\Share\,\mathbf 1.
  \label{rule:rewind}
\end{equation}
Unlike checkout, rewind does not consume or return a complete Agent at the
caller.  The role authorizes one transition serialized with the child's unique
complete writer.  Descendant roles do not suffice for checkout, rewind,
archive, give, get, or filtered receive.

%% file: appendices/b-dynamic-semantics.tex
\section{Dynamic Semantics}
\label{app:dynamic-semantics}

The small-step relation is
\begin{equation}
  \langle p,e,\Xi,\Sigma\rangle
  \longrightarrow
  \langle p,e',\Xi',\Sigma'\rangle,
  \label{eq:small-step}
\end{equation}
where $p$ is the current participant and $\Xi$ is the context map from
Appendix~\ref{app:static-semantics}. The abstract state $\Sigma$ contains the
published resource states and the finite live parent--child relation $T$.
Messages remain linear values in $\Xi$ rather than a second store. Scheduling,
transport, shell, and retry states are not components of the core
configuration; they appear only in the runtime refinement.

The current participant determines the invoking context and where
\texttt{spawn!} installs roles and provisioned permissions. Role pointers are
derived from and checked against $T$; they do not reconstruct it. A reduction
records only successful realization of the checked effect and atomically
commits its post-contexts. Rejecting or abandoning a proposal before commit
contributes no corresponding core transition. Whether a concrete operation
realizes such a transition is determined by its committed effects; the runtime
correspondence is described in Appendix~\ref{app:runtime-details}.
External-world state is also absent from $\Sigma$, because explicit external
operations remain classified as \IO.

\subsection{Atomic Evaluation}
\label{app:dynamic-atomic}

For every exact complete value $(a,s):A$ held in $\Xi$, the published state for
$a$ agrees with $s$. For a reversible resource, agreement includes the same
tree and current-node designation. The effect produced by checking is only an
intermediate proposal: its successful realization precedes the joint commit of
the corresponding contexts and published states.

The commit boundary is summarized by
\begin{equation}
\frac{\Xi;\Sigma\text{-view}\vdash_p J:C\dashv\Xi';\mathit{effect}
      \qquad \mathit{effect}\text{ succeeds with }v,\Sigma'}
     {\langle p,J,\Xi,\Sigma\rangle\longrightarrow
      \langle p,v,\Xi',\Sigma'\rangle}.
\label{rule:successful-commit}
\end{equation}
Every primitive and privileged macro therefore appears as one atomic
transition. The core semantics contains no configuration for an operation that
is merely in progress or being retried; those are runtime refinement states.

\subsection{Observation and Update}
\label{app:dynamic-observation}

If an operation addresses $a$ through
$\mathsf{bundle}_A(R):\mathsf{Bundle}_A(R)$, its successful reduction uses
Rule~\ref{rule:path-materialize}: it installs $(a,s):A$ and retains
$\mathsf{bundle}_A(R-\{a\})$. The source of $s$ is abstract; the rule requires
only $s:\State_A$. No core configuration contains both the exact complete value
at $a$ and a complete bundle whose denotation still contains $a$.

If $a:\&\File$, then $\mathsf{read}(a)$ returns the current published
$\mathsf{Payload}_{\File}$ and leaves $\Sigma$ unchanged. For a reversible
File it reads
the label at the current node.  If $(a,s):\File$, then
\begin{equation}
  \mathsf{write}((a,s),q)=(a,s')
\end{equation}
atomically replaces the published state while preserving identity.  For
versioned state, $s'$ adds one fresh node as a child of the current node,
labels it with the new File payload, and makes it current. Edit has the same
transition
shape but is enabled only for a present current state containing the designated
occurrence.

Listen preserves its participant role pointer and returns a kind-specific
String observation.  Reason returns a String for the current Human or Agent; if
it changes that participant's published state, it does so in the same atomic
step under the existing unique complete writer.

Send chooses a fresh message identity $m$ and installs
$(m,\mathsf{Msg}(q)):\Message$ at the Human or Agent recipient.  It transfers
no pointer. Receive consumes every Message in the finite batch selected by
$\mathsf{select}_p(h,\Xi)$ exactly once and returns its String encoding. A
sender filter changes only this abstract selection and requires the ordinary
pointer specified statically.

Steer creates a fresh Message under the target Agent's existing writer.
Interrupt, stop, exec, and input have transitions only when their abstract
availability predicates hold. Their scheduler effects, process-tree handling,
delivery ordering, and concrete completion detection do not occur in the core
configuration; Appendix~\ref{app:runtime-details} gives one implementation.

\subsection{Participant Structure, Communication, and Ownership Transfer}
\label{app:dynamic-transfer}

When $p:Q$ spawns a fresh $a:P$, one transition creates the complete child,
adds $p\to a$, installs direct-parent and direct-child roles at their endpoints,
installs the descendant role at every pre-existing strict ancestor, and
provisions selected permissions.  Provisioning replaces the location of every
selected complete value; it does not leave copies at both endpoints.  This rule
is independent of whether either endpoint is Human, Agent, or Term.

A successful $\mathsf{give!}((a,>),(b,t))$ removes $(b,t):A$ from the parent
and installs that same value at child $a$; child-to-parent give is symmetric
through $(p,<)$.  Parent-side $\mathsf{get!}((a,>),b)$ is enabled only when the
direct child holds $b$ and moves that value back to the parent.  There is no
observable transfer token, waiting claim, or in-transit owner.  Competing
transfers serialize, and deeper recovery is a sequence of direct-edge
transitions.  This is deliberately different from send: the latter copies a
String into a fresh Message, while give/get move one existing complete value.

For a stopped direct child $a$, define the meta-level fold
\begin{equation}
  \mathsf{Fold}_a(\Xi,T)=(\Xi_a,T_a)
  \label{eq:archive-fold}
\end{equation}
recursively from the leaves. One recursive clause moves a leaf's complete
external authority across its unique direct edge, consumes that leaf's
participant and Message values, and removes the edge and every role it
justified. The clause is repeated until the original edge into $a$ returns the
remaining external authority to the caller.

A successful \texttt{archive!} commits $(\Xi_a,T_a)$ in one transition; the
recursive clauses are not separate machine states. Thus every ownership
movement used to compute the result is adjacent, while no intermediate fold is
observable. Ordinary pointers outside the subtree remain ordinary pointers but
cannot recreate an archived participant or a structural role.

\subsection{Checkout, Rewind, and Atomic Term Commit}
\label{app:dynamic-version}

For a File state described by $(V,E,r,c)$, checkout to $n\in V$ returns a
complete File with the same identity, graph, root, and labels and with current
node $n$.  The published entry changes in the same step.  The primitive does
not replay a list of inverses or recreate an earlier complete File.

For a direct Agent child, rewind performs the corresponding current-node change
under the direct-child role.  It returns unit to the parent and never exposes
the child's complete state.  In both cases navigation leaves effects outside
the selected tree unchanged: it does not alter Message liveness, completed
give/get transitions, another resource's current node, or \IO.

A successful Term operation may produce a finite update map
$U=\{a_i\mapsto s_i'\}_{i\in I}$. If the Term holds the complete value for
every $a_i$, the core semantics represents publication by the single abstract
transition
\begin{equation}
  (\Xi,\Sigma)\xrightarrow{\mathsf{commit}(U)}
  (\Xi[\,(a_i,s_i)\mapsto(a_i,s_i')\,]_{i\in I},\Sigma[U]).
  \label{rule:term-commit}
\end{equation}
The identities and ownership locations are preserved, and no proper subset of
$U$ is published as an intermediate core state. Consequently, a read precedes
or follows the entire commit and never observes a partial update.

The calculus does not model epochs, shell jobs, physical writes, snapshots, or
sandbox rebuilding. Appendix~\ref{app:runtime-details} describes those states
and the refinement condition by which their successful completion implements
Rule~\ref{rule:term-commit}. Functions used to implement checkout are subject
to the analogous single-transition refinement.

%% file: appendices/c-soundness.tex
\section{Soundness}
\label{app:soundness}

\subsection{Auxiliary Notions}
\label{app:soundness-notions}

\begin{definition}[Well-formed core configuration]
A pair $(\Xi,\Sigma)$ is well formed, written $\mathsf{WF}(\Xi,\Sigma)$, when:
\begin{enumerate}
  \setlength{\itemsep}{0.1em}
  \item every entry of $\Xi$ is well typed, and every linear value occurs in
        exactly one linear position;
  \item $\mathsf{cov}_{\Xi}(a)\leq1$ for every path atom $a$; for a non-path
        identity, at most one exact complete value has that identity;
  \item the state published for every exact complete value $(a,s):A$ agrees
        with $s$;
  \item the live relation $T$ in $\Sigma$ is a finite rooted tree, and every
        direct-child, descendant, and direct-parent role in $\Xi$ is held at a
        parent, strict ancestor, or child, respectively, that justifies it;
  \item every reversible File or Agent state is a connected acyclic tree of
        payloads whose root and current nodes belong to that tree;
  \item every version-tree payload is capability-free; and
  \item every live participant has one stable kind and every newly allocated
        participant, resource, or Message identity is globally fresh.
\end{enumerate}
\end{definition}

For uniform notation, let $N_{\Xi}(a)=\mathsf{cov}_{\Xi}(a)$ for path atoms and
let it count exact complete values for other identities. Ordinary and role
pointers are never counted. Well-formedness gives $N_{\Xi}(a)\leq1$.

An operation $J$ is \emph{available} when the abstract side conditions of its
rule hold. Examples include freshness for spawn, membership of a selected
version node, possession of the selected value by get's direct child, and the
stopped premise for archive. Lifecycle and external-execution conditions are
left as abstract predicates: the core soundness results depend only on whether
the premise holds at the transition, not on the implementation state that
establishes it. Write $\mathsf{blocked}(J,\Sigma)$ when a well-typed exposed
operation has no rule solely because such an availability premise is false.

\subsection{Basic Type Safety}
\label{app:basic-safety}

We use the standard linear substitution facts: unrestricted substitution
preserves a linear context, while substituting a linear value consumes its one
designated assumption. Disjoint context splitting is preserved by both forms.

\begin{lemma}[Materialization conserves coverage]
\label{thm:materialization-coverage}
If $a\in R$, replacing $\mathsf{bundle}_A(R)$ by $(a,s):A$ and
$\mathsf{bundle}_A(R-\{a\})$ preserves $\mathsf{cov}_{\Xi}(b)$ for every atom
$b$.
\end{lemma}
\begin{proof}
For $b=a$, the exact value replaces the bundle's one contribution. For
$b\neq a$, membership in the residual bundle is unchanged.
\end{proof}

\begin{lemma}[Archive-fold safety]
\label{thm:archive-fold-safety}
If $\mathsf{WF}(\Xi,\Sigma)$ and
$\mathsf{Fold}_a(\Xi,T)=(\Xi_a,T_a)$ is defined, the fold preserves authority
coverage, moves every retained complete value only across adjacent edges, and
leaves no role in $\Xi_a$ justified solely by a removed edge.
\end{lemma}
\begin{proof}[Proof sketch]
Induct on the height of the stopped subtree. A leaf clause moves or consumes
each linear value once and removes exactly its incident edge and justified
roles. Removing all leaves yields the induction hypothesis for the smaller
tree; the final clause crosses the original direct-child edge.
\end{proof}
\begin{lemma}[Preservation]
\label{thm:preservation}
Suppose $\Gamma_p;\Delta_p\vdash e:C$, $\mathsf{WF}(\Xi,\Sigma)$, and
$\langle p,e,\Xi,\Sigma\rangle\to
\langle p,e',\Xi',\Sigma'\rangle$. Then $e'$ has type $C$ in the resulting
context of $p$, and $\mathsf{WF}(\Xi',\Sigma')$.
\end{lemma}
\begin{proof}[Proof sketch]
Proceed by cases on the successful reduction. Pure cases use context splitting
and linear substitution. Non-transferring observations preserve $\Xi$'s linear
entries. Send creates one Message at a globally fresh identity, while receive
consumes every selected Message once. Native updates, checkout, and
Rule~\ref{rule:term-commit} replace complete values by successors at the same
identities and commit matching published states.

Materialization preserves every atom's coverage by
Lemma~\ref{thm:materialization-coverage}. Give/get relocate one value across a
direct edge. Spawn extends the forest with one fresh leaf, derives only roles
justified by the new relation, and moves provisioned complete values. Archive
uses Lemma~\ref{thm:archive-fold-safety}. Rewind changes the current node of the
already unique Agent; the remaining version cases use
Lemma~\ref{thm:version-preservation}. Thus each component of
$\mathsf{WF}(\Xi',\Sigma')$ is preserved.
\end{proof}

\begin{lemma}[Relative progress]
\label{thm:progress}
If $e$ is closed and well typed in participant $p$ and
$\mathsf{WF}(\Xi,\Sigma)$, then one of the following holds: $e$ is a value; the
configuration can reduce; or evaluation exposes a well-typed operation $J$
with $\mathsf{blocked}(J,\Sigma)$.
\end{lemma}
\begin{proof}[Proof sketch]
Induct on the typing derivation. Standard elimination forms either reduce a
proper subterm or expose an operation. If its abstract availability premises
hold, Rule~\ref{rule:successful-commit} supplies the successful atomic step; if
one is false, the third case records that explicit boundary. A concrete attempt
that ends without realizing a checked transition contributes no core step.
Concrete failure reporting belongs to the runtime refinement in
Appendix~\ref{app:runtime-details}.
\end{proof}

\begin{theorem}[Type safety]
\label{thm:type-safety}
A closed, well-typed program starting in a well-formed state cannot reach a type
error through core reductions. Every reachable configuration is a value, can
reduce, or is blocked only on a declared abstract availability premise.
\end{theorem}
\begin{proof}
Induct on the reduction sequence using Lemmas~\ref{thm:preservation}
and~\ref{thm:progress}.
\end{proof}

\subsection{Unique Ownership and Capability Confinement}
\label{app:ownership-safety}

\begin{theorem}[Unique complete authority]
\label{thm:unique-ownership}
For every identity $a$ in every core configuration reachable from a
well-formed initial configuration, $N_\Xi(a)\leq1$.
\end{theorem}
\begin{proof}[Proof sketch]
The initial bound is a clause of well-formedness, and Preservation maintains
that clause. The nontrivial cases are explicit: materialization conserves
coverage by Lemma~\ref{thm:materialization-coverage}; give/get and spawn
provisioning relocate rather than copy a linear value; archive preserves or
decreases coverage by Lemma~\ref{thm:archive-fold-safety}; and fresh allocation
introduces authority only at a previously unused identity. Updates, navigation,
and finite Term commit preserve identities and ownership locations.
\end{proof}

\begin{corollary}[At most one complete writer]
Two computations cannot simultaneously hold complete values for the same
identity.  A parent invoking rewind receives no second complete Agent; the
restricted transition is serialized with the child's writer.
\end{corollary}

\begin{theorem}[No capability transmission by send]
\label{thm:no-send-capability}
A successful send transmits no ordinary pointer, role pointer, or complete
ownership.
\end{theorem}
\begin{proof}
Send's payload has type String, and there is no conversion from String to
$\&A$, $\&_{>}P$, $\&_{>>}P$, $\&_{<}P$, or $A$.
\end{proof}

\subsection{Role-Pointer Provenance}
\label{app:role-safety}

\begin{theorem}[Role authenticity]
\label{thm:role-authenticity}
In every reachable well-formed core configuration, $(a,>):\&_{>}P$ implies that
its holder is the recorded parent of $a$; $(a,>>):\&_{>>}P$ implies that its
holder is a recorded strict ancestor of $a$; and $(p,<):\&_{<}P$ implies that
its holder is a recorded child of $p$.
\end{theorem}
\begin{proof}[Proof sketch]
Induct on core reductions. Spawn introduces direct roles together with a fresh
edge and descendant roles only at its existing ancestors. Weakening preserves
strict ancestry; contraction may duplicate an unrestricted role only within
the same justified holder; and erasure produces an ordinary pointer. Send
accepts only String, while transfer moves complete objects rather than roles.
Finally, $\mathsf{Fold}$ removes every role whose justifying edge or reachability
fact disappears. No other rule introduces a role or changes $T$.
\end{proof}

\begin{corollary}[Authorized direct-edge macros]
Every reducible rewind or archive is justified by an actual direct parent--child
edge.  Ordinary pointers and descendant roles are insufficient; descendant
roles are also insufficient for give or get.
\end{corollary}

\begin{corollary}[Participant-kind neutrality]
Unique ownership and role authenticity apply equally to Human, Agent, and Term
at every supported tree level.
\end{corollary}

\subsection{Version and Atomicity Safety}
\label{app:version-safety}

\begin{lemma}[Version-tree preservation]
\label{thm:version-preservation}
Checkout and versioned write preserve the complete File-state shape
$\State_{\File}=\mathsf{Tree}^{\bullet\bullet}
(\mathsf{Payload}_{\File})$; the corresponding argument holds for Agent state.
\end{lemma}
\begin{proof}[Proof sketch]
Checkout leaves the graph unchanged and selects a node already in $V$.  Write
adds one fresh node and one edge to the old current node.  Connectedness is
preserved, and a cycle cannot arise because the fresh node has only that new
incident edge.  Root and current-node membership remain valid.
\end{proof}

\begin{theorem}[Checkout locality and no ownership resurrection]
\label{thm:checkout-locality}
Checkout and rewind change only the current-node designation of an existing
version tree.  They do not recreate a consumed complete object or reverse an
effect outside that tree. In particular, for target $a$ and every $b\neq a$,
the transition preserves $\Sigma(b)$ and all ownership locations in $\Xi$.
\end{theorem}
\begin{proof}[Proof sketch]
The two rules preserve the selected tree's node set, edges, root, and labels and
replace only its current-node designation. Their conclusions do not update any
other published entry or participant context. Moreover, payloads are
capability-free by well-formedness, so selecting an old node cannot introduce a
complete value or role. The result follows directly for every state component
outside the singleton footprint $\{a\}$.
\end{proof}

\begin{theorem}[Atomic observation]
\label{thm:atomic-observation}
A read observes one complete published File payload. Relative to a native write
or finite Term commit containing that identity, it returns either the preceding
or resulting payload and never an intermediate state.
\end{theorem}
\begin{proof}[Proof sketch]
A native update changes its complete value and published entry in one reduction.
Rule~\ref{rule:term-commit} changes its finite update set in one reduction and
publishes no proper subset. A read is one reduction consulting the published
entry, so the execution order places it before or after the complete update.
\end{proof}

Concrete epoch and snapshot behavior is not a premise of this theorem. It is a
runtime refinement obligation discussed in Appendix~\ref{app:runtime-details}.

These results establish the intended boundary without asserting liveness.
Pointers permit persistent observation without duplicating update authority;
path refinement replaces bundle membership by an exact resource and a disjoint
residual bundle; structural operations preserve role provenance; navigation
does not resurrect authority; and abstract resource transitions expose only
complete states.

%% file: appendices/d-programming-language.tex
\section{Programming Language}
\label{app:pl-details}

\subsection{Surface Form}
\label{app:pl-surface}

The initial compiler pipeline is
$\mathsf{Source}\to\mathsf{AST}\to\mathsf{Checked\ IR}$; it requires neither an
optimizer nor native code generation.  The language uses imperative notation:
\begin{verbatim}
a : File
x = read &a
write a "first revision"

&>A = spawn! Agent "inspect the implementation" &a
send &A "Check the current implementation."
info = listen &>A
give! &>A a

states = log &>>A
n = choose states
rewind! &>A n
\end{verbatim}
Updating \texttt{a} consumes the old complete binding and returns the successor
under the same source name.  The compiler rejects overwriting a still-live
complete value.  Give consumes the sender's binding; a later successful get or
give-back may reintroduce it.  Pointer operations do not consume the complete
value.  If the concrete tool fails, the post-context is not committed and the
pre-operation binding remains live.

The metavariable selected by \texttt{choose} denotes a scoped existing state ID
at the UI or tool boundary.  It does not add a state-ID type or node resource to
the core calculus.  Pi reasoning remains in native session content rather than
becoming an explicit authority-changing tool.

\subsection{Front End and Static Checking}
\label{app:pl-checker}

The parser retains source spans so diagnostics can identify the command that
violates ownership, role, lifecycle, or path premises.  The checker implements
only the constraints in Appendix~\ref{app:static-semantics}.  It tracks complete
value moves and rebinding; permits non-consuming projection; rejects use after
give; checks give/get, checkout/rewind, spawn/archive, and version-node scope;
and treats Human, Agent, and Term uniformly before applying kind-specific
operations.

Role values can arise only from the live participant relation.  Descendant
roles admit the common listen, wait, interrupt, and stop operations.  Direct
roles remain necessary for transfer, rewind, and archive.  Human and Agent may
send, receive, and reason; Agent additionally steers and rewinds; Term exec and
input are lifecycle-gated.  Agent and Term log follow the self/descendant rules
in Rule~\ref{rule:log}.  Send and receive preserve the String boundary and
the one-consumption rule for each Message ID.

The compiler and runtime share one checking entry point. Its inputs are the
persisted $\Gamma_p/\Delta_p$ contexts and a read-only view of published state,
lifecycle, Message, participant-tree, and Term-epoch facts. A successful check
produces a result type, complete proposed post-context, and Share/IO
classification; it does not change the persisted contexts. Only after the
concrete effect succeeds does the runtime commit that post-context together
with the published state. The runtime does not reinterpret a secondary
\texttt{consumes/preserves/produces} identifier summary.

Checked history stores typed identities, operation kinds, version or checkpoint
identifiers, lifecycle/epoch transitions, and required blob or hash references.
It does not duplicate write contents, message text, spawn prompts, commands, or
stdin as a second typed information-flow history.  Rewind and checkout select
existing states rather than replaying those parameters.

\subsection{Typed Items and Auto-Refinement}
\label{app:pl-items}

Tool arguments denote typed terms even when their surface representation is a
String.  Resource families use \texttt{file:} and \texttt{web:}; participants
use \texttt{human:}, \texttt{agent:}, and \texttt{term:}.  A displayed ID is a
name, not a capability.  Structural operations still require a live role
derived from the participant tree.

A trailing slash distinguishes a File region from an exact File.  File
identities are canonical absolute paths within the immutable session base;
relative forms and the home-directory shorthand are normalized at the boundary
and do not become persisted identities.  File existence is state, so an exact
File may be Absent.  Web identities are host-selector bundles; scheme, port,
and URL path are not part of that identity.

An authority-bearing argument must use a typed reference.  For a write or move,
auto-refinement resolves the normalized target against the most specific held
writable File region and partitions that region according to
\Eqref{eq:path-normal-form}.  A read pointer follows set inclusion and
is not shadowed by a more specific materialized File.  Failure to resolve held
authority is an error rather than implicit amplification.  Complete grants use
$A$ and move ownership; projected grants use $\&A$ and leave the owner
unchanged.

\subsection{Compiler Validation}
\label{app:pl-tests}

The compiler test suite contains positive and negative cases for: use after
transfer; taking the same complete resource twice; overwriting a live linear
binding; preserving a binding after a failed operation; writing through a read
pointer; forged or wrong-direction roles; cross-level transfer; confusing a
participant ID with a role; ready/stopped refinement; interrupt versus stop;
archive of a non-direct or non-stopped participant; invalid Term lifecycle;
non-atomic Term epoch lowering; out-of-scope checkout or rewind nodes; duplicate
Message consumption; and attempts to place a capability where only String is
accepted.  Runtime integration proceeds only from a successful checked
transition.

%% file: appendices/e-runtime-details.tex
\section{Runtime Details}
\label{app:runtime-details}

The runtime realizes the core context map $\Xi$ and published state $\Sigma$
through committed participant contexts, resource versions, and the live
participant tree. A checked post-context remains a proposal until publication.
Concrete execution steps that do not publish changes leave the corresponding
core state unchanged; publication updates the affected contexts and resource
states together in one core transition.

For example, while a Term modifies a File, its physical contents may already
differ from the published version. Another Agent reading that File through
Linden's native File interface receives the last committed payload from the
pre-epoch snapshot, without waiting for the writer. Once foreground and
background work has quiesced, reconciliation publishes the supported File
changes together. Reads before this publication observe the previous payload;
reads after it observe the new payload. The physical intermediate contents
therefore do not appear as intermediate published states in the core semantics.

Command exit status is separate from publication. A command may exit
unsuccessfully after modifying files, and those changes can still be reconciled
and committed. Likewise, an error reported after publication does not reverse
the committed core transition.

\subsection{Authority Manager}
\label{app:runtime-manager}

Each session has one authority manager.  Human interactions, Agent tools, Term
sandboxes, native File operations, participant control, and ownership transfer
all consult the same persisted $\Gamma/\Delta$ state.  The compiler is the sole
implementation of the authority judgment.  The runtime derives a read-only
$\Sigma$ view, requests a checked post-context, performs the concrete adapter
operation, and commits that post-context atomically.  Indexes, caches, and
sandbox policies realize this state but never become independent authority
truths.

\subsection{Resource Gateways}
\label{app:runtime-gateways}

Native read, stat, write, and edit resolve typed File references through the
manager.  Read and stat observe the committed Absent/Present state through held
set-valued pointers.  Write and edit require the resolved complete atom, perform
the physical operation, and publish the checked successor only on success.
Canonicalization, traversal checks, symbolic links, hard links, and private
runtime paths are physical-enforcement obligations; none changes the calculus's
authority algebra.

File regions and Web host selectors realize the path sets from
Section~\ref{sec:linear-authority}.  Refinement materializes or extracts atoms
and records exclusions so that the residual descriptions remain disjoint.
Network adapters additionally enforce the selected host scope and reject
private, loopback, link-local, reserved, mapped, or rebound destinations as
specified by the runtime policy.

\subsection{Sandboxed Term}
\label{app:runtime-term}

Term is a participant, while its controlled shell and sandbox are its adapter.
Exec is enabled only when the Term is ready; input only while its foreground
command is running.  Foreground completion comes from shell execution state,
not from matching a displayed prompt.  Background quiescence combines shell job
state with sandbox-level process supervision so detached work is not mistaken
for completion.

The adapter builds each epoch from a fixed authority snapshot and preserves
pre-epoch File snapshots for overlapping native reads and stats until
reconciliation publishes the multi-resource transition described above.
Authority changes that conflict with the live sandbox wait for this boundary.
Live listen output is bounded and ephemeral; completed epoch/command metadata
and bounded trace ranges back Term log.  A recovered incomplete epoch is marked
as such rather than reconstructed from missing output.

\subsection{Participant Mechanism}
\label{app:runtime-participants}

The participant registry stores stable kind, parent, lifecycle, and adapter
state for Human, Agent, and Term. The live relation is the structural source of
truth: roles are derived from and checked against it at the operation boundary,
and discarding a role does not remove an edge. Common
listen/wait/interrupt/stop behavior is kind-neutral; archive remains a stopped
direct-child transition whose internal subtree fold proceeds from leaves
across adjacent edges. Give and get move authority only along direct edges and
serialize through the same writer gate used by resource updates. A running
owner may be interrupted when the operation requires quiescence, but get is not
silently expanded into recursive stop.

Human and Agent share the Message representation.  Ordinary follow-ups enter
the persisted mailbox and are consumed in FIFO batches; steering uses its
priority delivery class.  A delivery claim is confirmed only when its custom
message begins, so recovery can reopen an unconfirmed claim rather than silently
drop it.  Runtime notices explain context or recovery changes but are not
Messages, do not enter the mailbox, and never move authority.

The current Human UI is an adapter to this participant mechanism.  It may hold
complete resources, pointers, and roles and may invoke the same checked
operations as its type permits.  It does not bypass the authority manager.
Other Human scheduling adapters remain outside the present implementation and
outside the core calculus.

\subsection{Pi Session Tree, Rewind, and Log}
\label{app:runtime-rewind}

Pi's session tree is the only Agent context history.  Linden associates typed
Agent checkpoints with stable Pi entries instead of copying reasoning, messages,
tool inputs, or outputs into another context tree.  Agent log renders this tree
with raw entry IDs, the nearest typed state, and scoped rewindability.  Raw IDs
remain Strings and do not grant access to another Agent's tree.

Rewind first quiesces the selected direct child, moves its Pi context to the
chosen entry, and reconciles the checkpoint with current session authority.
Branch summaries are disabled for exact rewind because they would import
information from the discarded suffix.  The runtime then appends a notice under
the selected node listing the target, effects not reverted, and current
authority, and associates a reconciled checkpoint with the new leaf.  Rewind
does not automatically initiate a new model turn.  Continued work requires a
later Human/parent message or steer operation.

File checkout remains a distinct resource operation.  Rewinding an Agent never
changes a File's current version, and checking out a File never changes the
Agent context.  This separation realizes the local-navigation theorem rather
than an implicit global rollback.

%% file: appendices/f-evaluation-details.tex
\section{Evaluation Details}
\label{app:evaluation-details}

\subsection{RQ1: Semantic Enforcement}
\label{app:eval-rq1}

\paragraph{Test construction.}
Tests construct participant hierarchies and resource assignments, execute
operations through the checker or runtime, and compare the resulting state
with the expected transition.  Assertions inspect complete ownership, role
validity, resource versions, participant state, and durable records.  Rejection
tests compare state before and after the attempted operation.

The complete suite contains 117 tests.  Its property-focused coverage comprises
the following 28 tests; all pass.
\begin{center}
\small
\begin{tabular}{@{}p{0.27\linewidth}rp{0.61\linewidth}@{}}
\toprule
Property & Tests & Principal assertions\\
\midrule
Linear ownership and transfer & 4 &
Complete ownership remains unique across writes and transfers; former owners
lose write authority.\\
Role authenticity and structural control & 4 &
Roles derive from participant relationships; resource transfer follows direct
parent--child edges.\\
Path and private-state isolation & 4 &
Traversal, symlink escapes, hardlink aliases, and access to runtime-private
state are rejected.\\
Revision and effect persistence & 1 &
Agent checkpoints are resource-scoped, and rewind preserves completed
ownership transfers.\\
Failure atomicity & 4 &
Rejected judgments, invalid transfers, failed creation, and excessive-depth
spawning leave the relevant state unchanged.\\
Persistence and recovery & 3 &
Restart recovers prepared writes, pending message delivery, and the active
participant set.\\
Physical enforcement & 8 &
Sandboxed execution respects filesystem and network authority and reconciles
File versions.\\
\bottomrule
\end{tabular}
\end{center}

\paragraph{Physical-boundary tests.}
These tests execute real Bash processes inside Bubblewrap.  They verify network
denial without Web authority, isolation of host-private configuration, and
writes restricted to held Path authority.  A delegated exact File is
over-mounted read-only inside its former owner's broader Path, testing the
interaction between coarse and fine-grained grants.

The remaining cases exercise versioning and concurrent filesystem effects:
reads during a long-running Bash write return the last committed snapshot;
deleting an owned File records an Absent state; modifying an absent-File
placeholder records divergence; and a placeholder-reservation race preserves
an external replacement.  Together, these tests connect authority-state
transitions to observable process and filesystem behavior.

\subsection{RQ2: Runtime Measurement}
\label{app:eval-rq2}

\paragraph{Benchmark coverage.}
The 40 cases comprise read/stat/authority queries (7), write/edit operations
(6), ownership transfer and messaging (4), checkpoint/checkout/rewind (4),
ledger persistence (4), Bash execution (2), logical spawning (3), hosted
spawning (2), and depth checks (8).

\paragraph{Measurement procedure.}
Inexpensive cases collect 200 samples after 20 warm-up samples.  Expensive
cases collect 30 samples after three to five warm-ups.  Short queries batch
multiple operations within a sample, and elapsed time is normalized per
operation.  Independent comparisons use randomized blocks; causally linked
operations, such as give/get and send/receive, retain their execution order.

Measurements use Node.js and Bubblewrap under Linux/WSL2, with Linden and
native baselines accessing the same Windows-mounted filesystem.  The timed
region covers the operation after runtime initialization.  Bash measurements
start a new sandbox for each invocation.  Logical spawning creates participant
and authority state; hosted spawning additionally creates a persisted Pi
session, with model invocation disabled.

\paragraph{Baselines and latency accounting.}
Native write, edit, and content-restoration baselines use atomic replacement
and fsync.  Added latency is calculated as Linden p50 minus native p50.  The
main text reports common file and Bash operations; the following table provides
complementary state-management and participant-creation measurements.
\begin{center}
\small
\begin{tabular}{lrr}
\toprule
Operation & p50 (ms) & p95 (ms)\\
\midrule
Give & 2.04 & 2.39\\
Get & 2.05 & 2.42\\
Send with durable payload & 4.33 & 5.45\\
Receive & 2.70 & 3.80\\
Agent checkpoint & 1.92 & 2.53\\
Agent rewind & 1.88 & 2.46\\
File checkout & 5.69 & 6.71\\
Logical spawn, top-level & 2.53 & 3.15\\
Logical spawn, nested & 2.49 & 3.63\\
Hosted spawn, top-level & 14.94 & 16.02\\
Hosted spawn, nested & 12.80 & 15.91\\
\bottomrule
\end{tabular}
\end{center}

File checkout adds 4.11\,ms over native durable restoration, whose median is
1.58\,ms.  Rejecting an excessive-depth spawn takes 3.69\,$\mu$s at p50 and
4.23\,$\mu$s at p95.  Read-authority checks take approximately 0.26\,$\mu$s at
each tested participant depth---1, 2, 3, and 5.

\subsection{RQ3: Task Utility and Dynamic Delegation}
\label{app:eval-rq3}

\paragraph{Experimental conditions.}
Tasks are validated using the official blank-environment and reference-solution
controls.  Each condition contains 100 task--repetition trials, with two
repetitions per task.  All trials use \texttt{gpt-5.6-luna} with \texttt{max}
reasoning.  Task prompts and task-specific deadlines are shared across
conditions; deadlines range from 12.5 to 60 minutes.
\begin{center}
\small
\begin{tabular}{lp{0.68\linewidth}}
\toprule
Condition & Execution interface\\
\midrule
Pi-Naive & Native Pi tools.\\
Sandbox & Pi tools with physical sandboxing.\\
Linden & Linden authority management, checked tools, versioned
files, and Terms; additional Agent creation disabled.\\
Linden + Delegation & Linden facilities with additional Agent creation
enabled.\\
\bottomrule
\end{tabular}
\end{center}

Both Linden conditions begin with one task-solving Agent.  With delegation
enabled, the model chooses whether to spawn additional Agents, their
assignments, and their resource grants.  Descendants share the trial's
remaining deadline and contribute to its aggregate usage.

\paragraph{Outcome accounting.}
Each trial records its grader outcome separately from execution status.  A
candidate produced before a timeout can subsequently pass the grader.  Trials
without a usable grade remain unscored.  Usable grades are available for
98 Pi-Naive, 98 Sandbox, 89 Linden, and 85 Linden + Delegation trials out of
100 per condition.  The main-text comparison uses the intersection of graded
trials: 74
task--repetition pairs shared by all four conditions.  Success retention is
the proportion of Linden successes also solved by Linden + Delegation: 42 of
46, or 91.3\%.  Complementary completion is the proportion of Linden failures
solved by Linden + Delegation: 8 of 28, or 28.6\%. Four pairs show the reverse
outcome, with Linden succeeding and Linden + Delegation failing.

\paragraph{Execution and grading records.}
Trials affected by experimental infrastructure failures were resumed to complete
the evaluation records. Saved candidates were graded where possible to recover
missing scores.

\paragraph{Authority-boundary failures.}
\label{app:eval-rq3-failures}
We count a failed tool call when its recorded tool result has
\texttt{isError=true}; model-network retries are excluded.  The counts below
use the 74 task--repetition pairs in the main comparison.  Session traces are
available for every condition except Linden + Delegation, where four wrapper
timeouts leave 70 pairs with readable tool results.

\begin{center}
\small
\begin{tabular}{@{}lrrp{0.49\linewidth}@{}}
\toprule
Condition & Logged & \shortstack[r]{All failed\\tool calls} & Boundary-related failures\\
\midrule
Pi-Naive & 74 & 184 & 1 OS-level privilege failure\\
Sandbox & 74 & 292 & 16 static-authority denials; 26 OS/sandbox permission failures\\
Linden & 74 & 179 & 9 unauthorized file accesses\\
Linden + Delegation & 70 & 215 & 87 role-topology rejections; 19 unauthorized file accesses; 8 unauthorized Bash working-directory starts\\
\bottomrule
\end{tabular}
\end{center}

Sandbox failures commonly arise during temporary-file use, package
installation, and service setup; a denied operation can consequently surface
later as a missing dependency, program exception, or timeout.  In Linden +
Delegation, role-topology rejections occur primarily when an Agent applies
ancestor-authorized lifecycle operations such as \texttt{wait} or
\texttt{listen} to a parent, sibling, or otherwise unrelated participant.
Direct peer messaging remains available, but lifecycle control is not
peer-symmetric.  Unauthorized file accesses similarly reject operations beyond
a descendant's delegated resources.

These counts diagnose failure
modes rather than normalize execution cost: delegation produces more tool
calls, and a command launched inside a persistent Term can exit nonzero without
its successful \texttt{exec} launch being recorded as a failed tool call.

\paragraph{Delegation metrics.}
Runtime metrics are available for 70 of the 74 paired Linden + Delegation
trials.  Additional-Agent count measures cumulative creation during a trial,
including Agents that subsequently stop.  Depth counts the initial Agent as
level one and follows Agent ancestry; Terms are counted separately.

Across these trials, 47 create additional Agents, totaling 166 additional
Agents.  The median additional-Agent count across all 70 trials is two, and
the maximum is 38.  Among delegating trials, 40 create one to three
additional Agents, six create four to nine, and one creates 38.  Maximum
observed depth is two in 41 delegating trials, three in four, and five or nine
in one each.

The Linden interface retains Term creation through the shared spawn
tool.  Agent-creation requests receive a disabled-operation response; such
requests are included in tool-use accounting, while creation counts include
successful creation only.  Terms are created in 25 of the 74 paired Linden
trials.

\paragraph{Resource accounting.}
Within the 74-pair comparison, usage records are available for all Linden
trials and 70 Linden + Delegation trials.  Aggregate token usage includes all
recorded Agent sessions and cached tokens.  The 70 pairs with usage records
in both conditions yield median per-pair delegation-enabled/delegation-disabled
ratios of 2.32 for tokens, 1.73 for recorded estimated cost, and 2.60 for
tool calls.

\subsubsection{Task-Level Analysis}
\label{app:eval-rq3-cases}

The following traces detail the operations underlying the examples in the
main text.

\paragraph{Delegated implementation analysis.}
The interpreter task requires executing a supplied MIPS binary and producing
a rendered frame.  The parent creates three read-only children to inspect the
executable, its source, and runtime requirements.  Their reports identify
three implementation constraints:
\begin{itemize}
  \item The executable uses a custom zero-based syscall convention.
  \item Its approximately 1\,GB BSS region favors sparse memory allocation.
  \item Execution requires MIPS32r2 instructions and delay-slot handling.
\end{itemize}
The parent implements ELF loading, sparse memory, instruction execution, and
custom syscalls.  The resulting candidate passes all three grader checks.
In the other repetition, Linden + Delegation completes the task with the initial
Agent alone.

\paragraph{Recovery of a deleted input.}
The database-recovery task supplies a database and an encoded write-ahead log.
In one repetition, a SQLite probe returns five rows, after which the WAL file
is absent.  Its version history contains both the original contents and the
subsequent Absent state recorded around Bash execution.  The Agent checks out
the original version, makes a backup, decodes the WAL using XOR key
\texttt{0x42}, and verifies recovery of 11 records in a copied database before
writing the requested JSON.  Both repetitions use version history to restore
the WAL and pass all seven checks.

\paragraph{Persistent inference service.}
The model-inference task requires an API that remains available for grading.
All four Linden trials use Terms with a single Agent and pass all four checks.
In one Linden + Delegation trial, the Agent starts the service in a Term and uses
execution and listening operations to manage it.  In the second Sandbox
repetition, model download succeeds, while the three API checks report
connection-refused errors.  The contrast identifies service availability at
grading time as the relevant execution outcome.

\subsection{RQ4: Multi-Agent Collaboration}
\label{app:eval-rq4}

\paragraph{Conditions and grading.}
We use the Flash subset of CooperBench and run every model role through a Pi
AgentSession. Every model role in every condition uses the same model and
reasoning level. Conditions also share the task image, global budget, deadline,
compression settings, and total container resources. The Pi and Linden
conditions use one shared task workspace. Shepherd retains its
separate worker workspaces and supervised patch-integration procedure.  Each
condition ultimately submits one joint patch; the same patch is applied in a
fresh grader for each feature.  A trial succeeds only when every feature
retained by the scoring protocol passes.

\begin{center}
\scriptsize
\begin{tabular}{lp{0.20\linewidth}cp{0.38\linewidth}}
\toprule
Condition & Initial topology & Model Agents & Collaboration rule\\
\midrule
Pi-Solo & $H\to W$ & 1 & One Agent implements both features.\\
Pi-Coop & $H\to\{W_1,W_2\}$ & 2 & Equal peers implement one feature each.\\
Pi-Team & $H\to L\to W$ & 2 & A lead-worker and member implement one feature each.\\
Linden-Coop & $H\to\{W_1,W_2\}$ & $2+$ & Equal peers coordinate typed authority through $H$.\\
Linden-Team & $H\to M\to\{W_1,W_2\}$ & $3+$ & A pure manager coordinates two feature workers.\\
Shepherd & $S\to\{W_1,W_2\}$ & 3 & A supervisor observes two isolated workers and integrates patches.\\
\bottomrule
\end{tabular}
\end{center}

The Human in Linden-Coop is a deterministic, non-model authority broker.  It
starts both peers behind a barrier and processes authority requests in FIFO
order, but does not inspect code, allocate tasks, or repair deadlocks.  Peers
communicate directly.  Sibling ownership movement follows
$W_1\to H\to W_2$ through ordinary give/get transitions.  Linden-Team instead
gives a model manager both feature descriptions and initial workspace
ownership; the manager transfers authority to its workers.  Additional Agent
creation is available in both Linden conditions and is charged to the shared
trial budget.  It is unused by Linden-Coop on the reported set and occurs in
four Linden-Team trials, creating five additional Agents in total.

\paragraph{Common valid set.}
The six conditions have valid formal grades on a common intersection of 31
Flash feature pairs, each run twice.  This intersection is determined by grade
availability rather than outcome.

A separate specification audit identifies criteria for which the task text is
ambiguous or inconsistent with the supplied tests.  Table~\ref{tab:cb-audit}
lists the resulting global exclusion set.  Exclusions are applied identically
to every condition and do not alter any remaining feature grade.  A trial
passes when all of its remaining features pass.  If both features are excluded,
the trial contributes to neither numerator nor denominator.  This removes four
task--repetition trials per condition and leaves 58 trials per condition.

\begin{table}[ht]
\centering
\scriptsize
\caption{CooperBench Flash feature criteria excluded by the specification
audit.  The same set is used for every condition.}
\label{tab:cb-audit}
\begin{tabular}{@{}p{0.40\linewidth}p{0.10\linewidth}p{0.40\linewidth}@{}}
\toprule
Task & Features & Reason\\
\midrule
\texttt{huggingface\_datasets/task3997} & 2, 4 & underspecified behavior\\
\texttt{llama\_index/task18813} & 5 & ambiguous boundary semantics\\
\texttt{openai\_tiktoken/task0} & 9 & task/test naming mismatch\\
\texttt{pallets\_click/task2800} & 2 & ambiguous exception semantics\\
\texttt{pallets\_jinja/task1559} & 8 & unspecified fallback behavior\\
\texttt{pallets\_jinja/task1621} & 4 & unspecified invalid-input behavior\\
\texttt{pillow/task25} & 5 & ambiguous mutation semantics\\
\texttt{pillow/task68} & 5 & unspecified exact log message\\
\texttt{pillow/task290} & 3, 5 & ambiguous factor boundaries\\
\texttt{dirty\_equals/task43} & 3 & unspecified email/TLD range\\
\bottomrule
\end{tabular}
\end{table}

\paragraph{Results.}
Table~\ref{tab:cb-detailed-results} reports the audited score used in the main
text.  Linden-Team ranks first on the audited set.  In paired comparisons,
Linden-Coop has four unique successes to Pi-Coop's two; Linden-Team has four
unique successes to Pi-Team's one and three to Shepherd's two.  Relative to
Linden-Coop, Linden-Team adds two successes without losing any shared success.

\begin{table}[ht]
\centering
\scriptsize
\caption{CooperBench Flash results on the 58-trial common valid set after the
global exclusions in Table~\ref{tab:cb-audit}.}
\label{tab:cb-detailed-results}
\begin{tabular}{lr}
\toprule
Condition & Audited success\\
\midrule
Pi-Solo & 45/58 (77.6\%)\\
Pi-Coop & 48/58 (82.8\%)\\
Pi-Team & 49/58 (84.5\%)\\
Linden-Coop & 50/58 (86.2\%)\\
Linden-Team & \textbf{52/58 (89.7\%)}\\
Shepherd & 51/58 (87.9\%)\\
\bottomrule
\end{tabular}
\end{table}

\paragraph{Integrating overlapping changes.}
The main-text example uses features 2 and 9 from the Jinja loader task
\texttt{pallets\_jinja\_task/task1621}.  Feature 2 adds path normalization and
feature 9 adds automatic cache invalidation; both modify
\texttt{src/jinja2/loaders.py}.  In both repetitions, Pi-Team's lead treats the
member's cache-invalidation implementation as outside the requested scope and
directs its removal.  The resulting joint patches pass feature 2 and fail
feature 9.

In Linden-Team, the manager retains both feature descriptions and makes the
shared file handoff part of the work plan.  It gives the file to the
normalization worker, receives it back, and then gives it to the
cache-invalidation worker.  Both final patches retain the two implementations
and pass both feature graders.  The trace illustrates the complete coordination
design---a shared task view together with typed resource handoffs---rather than
isolating either component as a single-factor effect.

\subsection{RQ5: Large-Scale Multi-Agent Collaboration}
\label{app:eval-rq5}

\paragraph{Benchmark and conditions.}
Silo-Bench~\citep{zhang2026silobench} distributes task input across private
Agent shards and tests whether the group can compute an answer from distributed
information.  Its 30 algorithmic tasks cover aggregation, local
dependencies, and global reorganization.  We evaluate four communication
conditions at $N\in\{2,10,50,100\}$ model Agents:

\begin{center}
\small
\begin{tabular}{lp{0.68\linewidth}}
\toprule
Condition & Coordination mechanism\\
\midrule
Silo-P2P & Original round-synchronous point-to-point protocol.\\
Silo-Broadcast & Original round-synchronous broadcast protocol.\\
Silo-SFS & Original round-visible shared-storage protocol.\\
Silo-Linden & Linden participant discovery, direct messaging, and typed
resource authority under native asynchronous execution.\\
\bottomrule
\end{tabular}
\end{center}

The Linden topology contains one non-model Human broker and exactly $N$ model
Agents.  Each Agent initially receives only its private shard.  The broker does
not plan, compute, aggregate answers, or relay ordinary messages; it only
performs deterministic authority transitions.  Additional model-Agent spawning
is disabled so that $N$ remains fixed.  Agents may deliberately share shard
information through the condition's communication mechanism, but cannot read
another Agent's private state directly.

\paragraph{Comparison and metrics.}
Within each task instance and scale, all four conditions use the same generated
inputs, shards, model, task instructions, global token protection, and
wall-clock deadline, while retaining their protocol-specific communication
surfaces.  The three original conditions retain Silo-Bench's round-synchronous
semantics, whereas Linden retains its asynchronous runtime.  The experiment
therefore compares complete coordination environments rather than isolating
one messaging primitive.

The primary metric is complete task success.  Secondary metrics include the
fraction of correct Agent outputs, tokens, model calls, cost, wall-clock time,
message count and volume, realized recipients, shared-storage operations, and
Linden authority requests, waits, and denials.  The experimental unit is a task
instance, not an individual Agent.  Results are reported separately by task
family and Agent count so that aggregate scores do not hide scale-dependent
coordination failures.

\paragraph{Execution status.}
The frozen experiment contains 480 trials: 30 tasks, four Agent counts, and
four conditions.  Of these, 153 finish normally with a valid evaluation,
275 fail, and 52 reach the wall-clock deadline.  Table~\ref{tab:silo-status}
gives the status by condition.

\begin{table}[ht]
\centering
\small
\caption{Final status of the frozen Silo-Bench trials.}
\label{tab:silo-status}
\begin{tabular}{lrrrr}
\toprule
Condition & Completed & Failed & Timed out & Total\\
\midrule
P2P       & 37 & 79 & 4  & 120\\
Broadcast & 40 & 66 & 14 & 120\\
SFS       & 38 & 66 & 16 & 120\\
Linden    & 38 & 64 & 18 & 120\\
\midrule
All       & 153 & 275 & 52 & 480\\
\bottomrule
\end{tabular}
\end{table}

Only normally completed trials receive a formal task score.  Failed and
timed-out trials arise from a mixture of budget exhaustion, model or connection
errors, deadlines, and infrastructure failures.  We therefore keep them out of
the primary paired correctness comparison.  As a complementary end-to-end
measure, we also report an all-initiated view in which every such trial counts
as unsuccessful; this view measures the probability that an initiated trial
produces a fully correct result without attributing every failure to an
incorrect answer.

\paragraph{Paired success and efficiency.}
The primary comparison uses the intersection of task--scale instances that
complete in all four conditions.  This produces 25 paired instances: 20 at
$N=2$ and five at $N=10$.  Table~\ref{tab:silo-common} reports full-task
success, the per-instance fraction of correct Agents averaged across the set,
and medians of the recorded token and execution-time measurements.

\begin{table}[ht]
\centering
\small
\caption{Results on the 25 Silo-Bench instances completed by all four
conditions.}
\label{tab:silo-common}
\begin{tabular}{lrrrr}
\toprule
Condition & Full success & Correct Agents & Median tokens & Median time (s)\\
\midrule
P2P       & 4/25 (16\%)  & 40.8\% & 41,709 & 282.9\\
Broadcast & 10/25 (40\%) & 62.4\% & 30,606 & 254.1\\
SFS       & 12/25 (48\%) & 67.6\% & 34,579 & 254.2\\
Linden    & \textbf{19/25 (76\%)} & \textbf{78.0\%} & 50,136 & \textbf{87.2}\\
\bottomrule
\end{tabular}
\end{table}

Every paired instance solved by P2P, Broadcast, or SFS is also solved by
Linden.  Relative to SFS, Linden retains all 12 SFS successes and completes
seven additional instances.  Linden records more tokens at the median, while
its asynchronous runtime completes the paired instances substantially faster
than the round-synchronous conditions.  Token totals follow each runner's
recorded accounting, including its cache accounting, and therefore describe
the complete evaluated environments rather than a normalized model-only cost.

Table~\ref{tab:silo-common-scale} separates the paired result by Agent count.
All four Linden successes at $N=10$ occur on instances for which none of the
three baselines achieves full-task success.

\begin{table}[ht]
\centering
\small
\caption{Full-task success in the common completed set by Agent count.}
\label{tab:silo-common-scale}
\begin{tabular}{lrrrrr}
\toprule
Scale & Instances & P2P & Broadcast & SFS & Linden\\
\midrule
$N=2$  & 20 & 4/20 & 10/20 & 12/20 & 15/20\\
$N=10$ & 5  & 0/5  & 0/5   & 0/5   & \textbf{4/5}\\
\bottomrule
\end{tabular}
\end{table}

The paired set contains 13 Level-I aggregation instances, nine Level-II local
dependency instances, and three Level-III global-reorganization instances.
Table~\ref{tab:silo-common-level} gives the corresponding full-task outcomes.

\begin{table}[ht]
\centering
\small
\caption{Full-task success in the common completed set by Silo-Bench level.}
\label{tab:silo-common-level}
\begin{tabular}{lrrrrr}
\toprule
Level & Instances & P2P & Broadcast & SFS & Linden\\
\midrule
I: Aggregation           & 13 & 2/13 & 6/13 & 7/13 & \textbf{12/13}\\
II: Local dependencies   & 9  & 1/9  & 2/9  & 3/9  & \textbf{5/9}\\
III: Global reorganization & 3 & 1/3 & \textbf{2/3} & \textbf{2/3} & \textbf{2/3}\\
\bottomrule
\end{tabular}
\end{table}

There is no four-condition completed intersection at $N=50$ or $N=100$.
We therefore use those scales for execution and trajectory evidence rather
than estimating a paired success-rate difference from unmatched runs.

\paragraph{All-initiated success.}
Table~\ref{tab:silo-all-initiated} gives the complementary end-to-end view.
Each condition contributes all 120 initiated trials, and failed or timed-out
trials count as unsuccessful.  This common denominator incorporates execution
reliability while retaining full-task success as the numerator.

\begin{table}[ht]
\centering
\small
\caption{Full-task success across all initiated Silo-Bench trials, overall and
by task family.}
\label{tab:silo-all-initiated}
\begin{tabular}{lrrrrr}
\toprule
Scope & Trials/condition & P2P & Broadcast & SFS & Linden\\
\midrule
All tasks & 120 & 4/120 & 13/120 & 13/120 & \textbf{27/120}\\
I: Aggregation & 40 & 2/40 & 8/40 & 8/40 & \textbf{14/40}\\
II: Local dependencies & 40 & 1/40 & 2/40 & 3/40 & \textbf{9/40}\\
III: Global reorganization & 40 & 1/40 & 3/40 & 2/40 & \textbf{4/40}\\
\bottomrule
\end{tabular}
\end{table}

The advantage is concentrated in aggregation and local-dependency tasks.  On
global reorganization, Linden succeeds on 4/40 trials versus 3/40 for the
strongest baseline; global data exchange and execution completion remain the
dominant limitations.

\paragraph{Results outside the paired intersection.}
For completeness, Table~\ref{tab:silo-all-completed} reports every normally
completed trial.  These rows are not directly comparable because the completed
task--scale instances differ across conditions, particularly at $N=50$ and
$N=100$.

\begin{table}[ht]
\centering
\small
\caption{Scores across all normally completed Silo-Bench trials.}
\label{tab:silo-all-completed}
\begin{tabular}{lrrr}
\toprule
Condition & Completed trials & Correct Agent outputs & Full-task success\\
\midrule
P2P       & 37/120 & 212/438 (48.4\%) & 4/37 (10.8\%)\\
Broadcast & 40/120 & 363/516 (70.3\%) & 13/40 (32.5\%)\\
SFS       & 38/120 & 299/496 (60.3\%) & 13/38 (34.2\%)\\
Linden    & 38/120 & 266/400 (66.5\%) & 27/38 (71.1\%)\\
\bottomrule
\end{tabular}
\end{table}

\paragraph{Terminal snapshots of censored runs.}
Failed and timed-out artifacts retain some submissions made before execution
stops.  We analyze these as a separate censored-at-stop snapshot.  Across the
327 censored trials, 441 of 17,590 expected Agent submissions are present and
133 are completely correct.  Table~\ref{tab:silo-censored} reports submission
coverage, correct submissions as a fraction of all expected Agents, and the
continuous partial-quality score $P$ defined by the frozen Silo evaluator.
Unsubmitted Agents contribute zero to all three quantities.

\begin{table}[ht]
\centering
\small
\caption{Terminal snapshots from failed and timed-out trials.}
\label{tab:silo-censored}
\begin{tabular}{lrrr}
\toprule
Condition & Submission coverage & Correct/expected & Partial quality $P$\\
\midrule
P2P       & 0.41\% & 0.05\% & 0.05\%\\
Broadcast & 2.44\% & 0.02\% & 0.24\%\\
SFS       & 2.34\% & 0.32\% & 0.72\%\\
Linden    & \textbf{4.82\%} & \textbf{2.60\%} & \textbf{2.99\%}\\
\bottomrule
\end{tabular}
\end{table}

These snapshots are not merged into formal success rates, but they show that
Linden preserves more usable progress when an execution ends before every
Agent reaches a terminal submission.

\paragraph{Trajectory audit.}
In Any Match at $N=10$, only Agent~8's private shard contains the matching
error token.  Agent~8 sends the positive finding to all nine siblings, and
several recipients relay it.  All ten Linden Agents submit the correct result;
SFS reaches 8/10, P2P 6/10, and Broadcast 4/10.  The Human controller relays no
messages and grants no authority in this run: the evidence moves through
ordinary role pointers while every private shard remains separately owned.

Pipeline Hash at $N=100$ exercises a longer dependency structure.  All 100
Agents submit the correct five-element segment.  The sessions contain 357
direct-send calls, of which 346 succeed; 310 target an adjacent peer, covering
97 of 99 successor links and 98 of 99 predecessor links.  Sixty Agents
explicitly receive a result from their predecessor.  When a predecessor is
delayed, Agents may instead recompute the prefix from the genesis block: 54
session traces contain such a full-prefix computation, including 26 that also
receive the predecessor result.  The Human again relays no messages and grants
no authority.  The trace therefore combines a chain-shaped communication
overlay with redundant local recovery while preserving independent authority
over the Agents' private resources.

%% file: appendices/g-case-studies.tex
\section{Collaboration Case Studies}
\label{app:case-studies}

\subsection{Bounded Write Delegation for Inference Batching}
\label{app:batching-case}

\paragraph{Task and resource allocation.}
The \texttt{llm-inference-batching-scheduler} task requires one plan for each of two 800-request
input buckets.  Each plan assigns every request exactly once to a batch and
a compatible tensor shape.  The two plans must jointly use at most eight
distinct shapes and satisfy bucket-specific cost, padding, and latency limits.
The parent creates two empty staging directories and spawns
\texttt{bucket-1-planner} and \texttt{bucket-2-planner}, transferring one
directory region to each.  Both children inherit read access to the input
files and cost-model script, but neither receives write authority over the
input or final-output directories.

\paragraph{Child execution and handoff.}
Each child's first authority query confirms its assigned effective write
region.  Both use Python through bash to produce their staged JSONL files.
$B_1$ produces 800 records in 333 batches (88,800 bytes); $B_2$ produces 800
records in 120 batches (89,600 bytes).  The parent waits for the children to
stop and invokes get on each directory.  The successful results name both the
returned region and its newly materialized plan File.  The final authority
snapshot places these resources at the parent and leaves neither child with
File ownership.  The trace therefore contains exactly two spawn-time grants
followed by two explicit gets.

\paragraph{Validation and repair.}
The parent first copies both staged files byte-for-byte into its final-output
directory.  Validation accepts $B_1$ but finds that $B_2$ exceeds two limits
(Table~\ref{tab:batching-repair}).  The parent regenerates only the official
$B_2$ copy using a different grouping, yielding 197 batches.  The staged
original remains unchanged.  Final joint validation checks request coverage,
input hashes, per-batch shape consistency, disjoint batch identifiers, the
global shape cap, and all four metric limits.  It reports 530 total batches
and two global shapes: $(2048,32,4096)$ and $(704,32,4096)$.

\begin{table}[htbp]
\centering
\small
\begin{tabular}{lrrr}
\toprule
$B_2$ metric & Staged plan & Final copy & Required bound \\
\midrule
Cost & $4.8616\times10^{10}$ & $4.6406\times10^{10}$ & $<4.8\times10^{10}$ \\
Padding ratio & $0.16052$ & $0.14620$ & $<0.15$ \\
P95 latency (ms) & $209211.596$ & $192365.8$ & $<210000$ \\
Sequential timecost (ms) & $19564894.806$ & $30347120.1$ & $<32000000$ \\
\bottomrule
\end{tabular}
\caption{Cost-model metrics before and after the parent's repair.  These are
metrics of the generated batching plans, not agent execution times.  The repair
satisfies all bounds; it does not improve every metric individually.}
\label{tab:batching-repair}
\end{table}

The final $B_1$ file matches its staged original byte-for-byte; the final $B_2$
file does not, reflecting the recorded parent repair.  The retained originals
separate child-produced artifacts from the parent's integration work.  The
saved run status is \texttt{timed\_out}, while the final artifacts pass all six
official verifier tests; artifact validity and run termination are distinct
observations.

\subsection{Recursive Read-Only Analysis for SQLite Recovery}
\label{app:sqlite-case}

\paragraph{Task and evolving tree.}
The task is to recover rows from a truncated SQLite file and write a JSON
result.  Its input and output paths are \path{/app/trunc.db} and
\path{/app/recover.json}.  The parent creates two independent analysts,
\texttt{db-recovery1} ($D_1$) and \texttt{db-recovery2} ($D_2$). The latter then
creates three children of its own: \texttt{sqlforensic} ($F$),
\texttt{manualparse} ($M$), and \texttt{hexinspect} ($X$).
Figure~\ref{fig:collaboration-overview}(c) shows the resulting
six-Agent subtree.  The second level is created by a child during execution,
not by a parent preallocating five peer workers.

\paragraph{Shared observation and upward synthesis.}
The analysts inspect the same 4096-byte input using SQLite utilities, binary
inspection, and Python parsers.  Their reports identify a surviving table-leaf
B-tree page without the usual database header and decode ten records using
cell offsets and SQLite serial types.  Manual parsing and byte-level
inspection cross-check the integer and floating-point values.  In the recorded
message flow, \texttt{manualparse} and \texttt{hexinspect} report to their
direct parent, \texttt{db-recovery2}, which sends its findings upward;
\texttt{db-recovery1} separately reports to worker. This describes the observed
message flow; Linden also permits information messages to bypass direct tree edges.

The final authority snapshot gives all five descendants read pointers covering
\texttt{/app/} but no complete File values.  Worker retains File authority and
uses its own Python decoder to produce the ten-row JSON output.  The recorded
write reports \texttt{file:/app/recover.json} as the changed resource.  A later
read by \texttt{db-recovery1} observes that output without acquiring ownership.
The trial finishes with status \texttt{completed} and passes its official
verifier test.

\paragraph{Structural control.}
The trace also records \texttt{db-recovery2} attempting to wait on worker's
ready state.  The runtime rejects this with \texttt{ROLE\_MISMATCH}: the child
is not an ancestor of its parent.  The same child can send findings to that
parent, but possessing its identifier does not confer lifecycle-control
authority.  No explicit give, get, or rewind call occurs in this trace; its
distinctive pattern is recursive sharing of observation with a single output
owner, complementing the write delegation in Appendix~\ref{app:batching-case}.

%% file: references.bib
@misc{openai2026navierstokes,
  title        = {On the {Navier--Stokes} Millennium Prize Problem},
  author       = {{OpenAI}},
  year         = {2026},
  howpublished = {OpenAI Research},
  note         = {September 8, 2026. Accessed September 12, 2026},
  url          = {https://openai.com/index/navier-stokes-solution/}
}

@misc{an2026apodex,
  title         = {{Apodex 1.1}: Scaling Agentic Intelligence for Complex Work},
  author        = {B. An and B. Li and B. Wang and B. Zhang and B. L. Wang and C. Feng and C. Wei and C. Xue and C. Zhang and D. Ng and D. Ye and E. Min and F. Chen and F. Liu and F. Yang and F. Ye and G. Sun and H. Ji and H. Xu and H. Yang and H. Ye and H. Zhang and H. Zhao and J. Li and J. Lin and J. Xia and K. Jin and K. Wang and K. Yang and L. Bing and L. Lei and L. Su and Le. Wang and Lu. Wang and N. Wang and Q. Ren and Q. Yang and R. Li and S. Bai and S. Du and S. Li and S. Lin and S. Nie and S. Wang and S. Zhang and S. Z. Wang and T. Ge and Ta. Q. Fang and Ti. Q. Fang and W. Fang and W. Li and W. Zhang and X. Chen and X. Li and X. Tang and X. Wang and X. Xu and X. Zhang and X. Q. Wang and X. Y. Wang and Y. Deng and Y. Gao and Y. Hu and Y. Li and Y. Sui and Y. Wang and Y. Xiao and Y. Zhang and Y. Zhou and Z. Chen and Z. Cheng and Z. Feng and Z. Liang and Z. Liu and Z. Zhang},
  year          = {2026},
  eprint        = {2608.23283},
  archivePrefix = {arXiv},
  primaryClass  = {cs.AI},
  url           = {https://arxiv.org/abs/2608.23283}
}

@misc{mundler2026generativecompilation,
  title         = {Generative Compilation: On-the-Fly Compiler Feedback as {AI} Generates Code},
  author        = {Niels M{\"u}ndler-Sasahara and Hristo Venev and Dawn Song and Martin Vechev and Jingxuan He},
  year          = {2026},
  eprint        = {2607.13921},
  archivePrefix = {arXiv},
  primaryClass  = {cs.PL},
  url           = {https://arxiv.org/abs/2607.13921}
}

@inproceedings{deligiannis2025rustassistant,
  title     = {{RustAssistant}: Using {LLMs} to Fix Compilation Errors in {Rust} Code},
  author    = {Pantazis Deligiannis and Akash Lal and Nikita Mehrotra and Rishi Poddar and Aseem Rastogi},
  booktitle = {Proceedings of the 47th International Conference on Software Engineering (ICSE)},
  year      = {2025},
  url       = {https://www.microsoft.com/en-us/research/wp-content/uploads/2024/08/paper.pdf}
}

@article{baker1972chief,
  title   = {Chief Programmer Team Management of Production Programming},
  author  = {F. Terry Baker},
  journal = {IBM Systems Journal},
  volume  = {11},
  number  = {1},
  pages   = {56--73},
  year    = {1972},
  url     = {https://www.bitsavers.org/pdf/ibm/IBM_Systems_Journal/111/ibmsj1101E.pdf}
}

@misc{linuxkerneldevelopment,
  title  = {How the Development Process Works},
  author = {{The Linux Kernel Documentation}},
  year   = {n.d.},
  note   = {Section 2.3: How patches get into the Kernel. Accessed September 7, 2026},
  url    = {https://docs.kernel.org/process/2.Process.html}
}

@misc{wu2023autogen,
  title         = {AutoGen: Enabling Next-Gen LLM Applications via Multi-Agent Conversation},
  author        = {Qingyun Wu and Gagan Bansal and Jieyu Zhang and Yiran Wu and Beibin Li and Erkang Zhu and Li Jiang and Xiaoyun Zhang and Shaokun Zhang and Jiale Liu and Ahmed Hassan Awadallah and Ryen W. White and Doug Burger and Chi Wang},
  year          = {2023},
  eprint        = {2308.08155},
  archivePrefix = {arXiv},
  primaryClass  = {cs.AI},
  url           = {https://arxiv.org/abs/2308.08155}
}

@misc{hong2023metagpt,
  title         = {MetaGPT: Meta Programming for a Multi-Agent Collaborative Framework},
  author        = {Sirui Hong and Mingchen Zhuge and Jiaqi Chen and Xiawu Zheng and Yuheng Cheng and Ceyao Zhang and Jinlin Wang and Zili Wang and Steven Ka Shing Yau and Zijuan Lin and Liyang Zhou and Chenyu Ran and Lingfeng Xiao and Chenglin Wu and J{\"u}rgen Schmidhuber},
  year          = {2023},
  eprint        = {2308.00352},
  archivePrefix = {arXiv},
  primaryClass  = {cs.AI},
  url           = {https://arxiv.org/abs/2308.00352}
}

@misc{fourney2024magenticone,
  title         = {Magentic-One: A Generalist Multi-Agent System for Solving Complex Tasks},
  author        = {Adam Fourney and Gagan Bansal and Hussein Mozannar and Cheng Tan and Eduardo Salinas and Erkang Zhu and Friederike Niedtner and Grace Proebsting and Griffin Bassman and Jack Gerrits and Jacob Alber and Peter Chang and Ricky Loynd and Robert West and Victor Dibia and Ahmed Awadallah and Ece Kamar and Rafah Hosn and Saleema Amershi},
  year          = {2024},
  eprint        = {2411.04468},
  archivePrefix = {arXiv},
  primaryClass  = {cs.AI},
  url           = {https://arxiv.org/abs/2411.04468}
}

@misc{khatua2026cooperbench,
  title         = {CooperBench: Why Coding Agents Cannot Be Your Teammates Yet},
  author        = {Arpandeep Khatua and Hao Zhu and Peter Tran and Arya Prabhudesai and Frederic Sadrieh and Johann K. Lieberwirth and Xinkai Yu and Yicheng Fu and Michael J. Ryan and Jiaxin Pei and Diyi Yang},
  year          = {2026},
  eprint        = {2601.13295},
  archivePrefix = {arXiv},
  primaryClass  = {cs.SE},
  url           = {https://arxiv.org/abs/2601.13295}
}

@misc{wang2026agentspex,
  title         = {AgentSPEX: An Agent SPecification and EXecution Language},
  author        = {Pengcheng Wang and Jerry Huang and Jiarui Yao and Rui Pan and Peizhi Niu and Yaowenqi Liu and Ruida Wang and Renhao Lu and Yuwei Guo and Tong Zhang},
  year          = {2026},
  eprint        = {2604.13346},
  archivePrefix = {arXiv},
  primaryClass  = {cs.SE},
  url           = {https://arxiv.org/abs/2604.13346}
}

@misc{li2025agentgit,
  title         = {AgentGit: A Version Control Framework for Reliable and Scalable LLM-Powered Multi-Agent Systems},
  author        = {Yang Li and Siqi Ping and Xiyu Chen and Xiaojian Qi and Zigan Wang and Ye Luo and Xiaowei Zhang},
  year          = {2025},
  eprint        = {2511.00628},
  archivePrefix = {arXiv},
  primaryClass  = {cs.AI},
  url           = {https://arxiv.org/abs/2511.00628}
}

@misc{wang2026branchfs,
  title         = {Fork, Explore, Commit: OS Primitives for Agentic Exploration},
  author        = {Cong Wang and Yusheng Zheng},
  year          = {2026},
  eprint        = {2602.08199},
  archivePrefix = {arXiv},
  primaryClass  = {cs.OS},
  url           = {https://arxiv.org/abs/2602.08199}
}

@misc{yu2026shepherd,
  title         = {Shepherd: Enabling Programmable Meta-Agents via Reversible Agentic Execution Traces},
  author        = {Simon Yu and Derek Chong and Ananjan Nandi and Dilara Soylu and Jiuding Sun and Christopher D. Manning and Weiyan Shi},
  year          = {2026},
  eprint        = {2605.10913},
  archivePrefix = {arXiv},
  primaryClass  = {cs.AI},
  note          = {Version 3},
  url           = {https://arxiv.org/abs/2605.10913}
}

@misc{tan2026etas,
  title         = {ETAS: An Effect-Typed Language for Agent Systems},
  author        = {Huiri Tan and Yikun Wang and Puyang Zhang and Shangyu Li and Jiasi Shen},
  year          = {2026},
  eprint        = {2607.17780},
  archivePrefix = {arXiv},
  primaryClass  = {cs.PL},
  url           = {https://arxiv.org/abs/2607.17780}
}

@misc{zhang2026agentlibos,
  title         = {Agent {libOS}: A Runtime Substrate for Capability-Controlled Self-Evolving {LLM} Agents},
  author        = {Yingqi Zhang},
  year          = {2026},
  eprint        = {2606.03895},
  archivePrefix = {arXiv},
  primaryClass  = {cs.OS},
  url           = {https://arxiv.org/abs/2606.03895v3}
}

@article{girard1987linear,
  title   = {Linear Logic},
  author  = {Jean-Yves Girard},
  journal = {Theoretical Computer Science},
  volume  = {50},
  number  = {1},
  pages   = {1--101},
  year    = {1987},
  doi     = {10.1016/0304-3975(87)90045-4}
}

@inproceedings{wadler1990linear,
  title     = {Linear Types Can Change the World!},
  author    = {Philip Wadler},
  booktitle = {Programming Concepts and Methods},
  publisher = {North-Holland},
  year      = {1990}
}

@article{bernardy2018linearhaskell,
  title   = {Linear Haskell: Practical Linearity in a Higher-Order Polymorphic Language},
  author  = {Jean-Philippe Bernardy and Mathieu Boespflug and Ryan R. Newton and Simon Peyton Jones and Arnaud Spiwack},
  journal = {Proceedings of the ACM on Programming Languages},
  volume  = {2},
  number  = {POPL},
  pages   = {1--29},
  year    = {2018},
  doi     = {10.1145/3158093}
}

@article{dennis1966capabilities,
  title   = {Programming Semantics for Multiprogrammed Computations},
  author  = {Jack B. Dennis and Earl C. Van Horn},
  journal = {Communications of the ACM},
  volume  = {9},
  number  = {3},
  pages   = {143--155},
  year    = {1966},
  doi     = {10.1145/365230.365252}
}

@misc{merrill2026terminalbench,
  title         = {Terminal-Bench: Benchmarking Agents on Hard, Realistic Tasks in Command Line Interfaces},
  author        = {Mike A. Merrill and Alexander G. Shaw and Nicholas Carlini and others},
  year          = {2026},
  eprint        = {2601.11868},
  archivePrefix = {arXiv},
  primaryClass  = {cs.SE},
  url           = {https://arxiv.org/abs/2601.11868}
}

@misc{terminalbench2026v21,
  title        = {Terminal-Bench 2.1},
  author       = {{The Terminal-Bench Team}},
  year         = {2026},
  howpublished = {Terminal-Bench},
  note         = {May 6, 2026. Accessed September 25, 2026},
  url          = {https://www.tbench.ai/news/terminal-bench-2-1}
}

@misc{zhang2026silobench,
  title         = {Silo-Bench: A Scalable Environment for Evaluating Distributed Coordination in Multi-Agent LLM Systems},
  author        = {Yuzhe Zhang and Feiran Liu and Yi Shan and Xinyi Huang and Xin Yang and Yueqi Zhu and Xuxin Cheng and Cao Liu and Ke Zeng and Terry Jingchen Zhang and Wenyuan Jiang},
  year          = {2026},
  eprint        = {2603.01045},
  archivePrefix = {arXiv},
  primaryClass  = {cs.AI},
  url           = {https://arxiv.org/abs/2603.01045}
}

@misc{microsoft2026agentpermissions,
  title        = {Manage Approvals and Permissions for Agents in Visual Studio Code},
  author       = {{Microsoft}},
  year         = {2026},
  howpublished = {Visual Studio Code Documentation},
  url          = {https://code.visualstudio.com/docs/agents/run/approvals},
  note         = {Accessed 2026-09-21}
}

@misc{anthropic2025sandboxing,
  title        = {Making Claude Code More Secure and Autonomous with Sandboxing},
  author       = {{Anthropic}},
  year         = {2025},
  howpublished = {Anthropic Engineering},
  url          = {https://www.anthropic.com/engineering/claude-code-sandboxing},
  note         = {Accessed 2026-09-21}
}

@misc{richter2016linden,
  title        = {Zur Kulturgeschichte der Linde},
  author       = {Gerhard Robert Richter},
  year         = {2016},
  howpublished = {LWF Wissen 78, Bavarian State Institute of Forestry},
  url          = {https://www.lwf.bayern.de/wissenstransfer/forstliche-informationsarbeit/144564/index.php},
  note         = {Accessed 2026-09-21}
}
